\documentclass[a4paper, thm-restate, cleveref, USenglish,authorcolumns,nolineno]{socg-lipics-v2021}
\usepackage{float}

\usepackage[normalem]{ulem}

\newcommand{\R}{\mathbb{R}}

\newcommand{\Fleft}{\ensuremath{F_\mathit{left}}}
\newcommand{\Fright}{\ensuremath{F_\mathit{right}}}

\usepackage{etoolbox}
\makeatletter
\patchcmd{\endabstract}{\subjclassHeading}{\iffalse}{}{}
\patchcmd{\endabstract}{\@keywords\fi}{\@keywords\fi\fi}{}{}
\makeatother

\hideLIPIcs

\usepackage{xcolor}
\definecolor{gridColor}{HTML}{CCCCCC}
\definecolor{blueDark}{HTML}{1E78B4}
\definecolor{blueLight}{HTML}{A6CEE3}

\usepackage{tikz}
\usetikzlibrary{arrows.meta}
\tikzset{hexlegs/.style={blueDark,line width=2.5pt},hexdot/.style={black},>={Triangle[length=5pt,width=5pt,sep=-3pt]}}
\newcommand{\hexlegs}[2][]{\ensuremath{\tikz[baseline]{\foreach \a in {#2} \draw[line cap=round,hexlegs,#1] (0,0.5ex) -- ++(\a:1.2ex);}}}
\newcommand{\hexlegsx}[2][]{\ensuremath{\tikz[baseline]{\foreach \a/\s in {#2}{%
  \tikzset{hexleg/.style/.expand once=\s}%
  \draw[line cap=round,hexlegs,#1,hexleg] (0,0.5ex) -- ++(\a:1.2ex);}}}}

\newcommand{\angL}{\hexlegs{0,60}}     % /_
\newcommand{\angLT}{\hexlegs{60,-60}}  % <
\newcommand{\angLf}{\hexlegs{0,-60}}   % \‾
\newcommand{\angG}{\hexlegs{180,120}}  % _\
\newcommand{\angGT}{\hexlegs{120,240}} % >
\newcommand{\angGf}{\hexlegs{180,-120}}% ‾/

\newcommand{\STangles}[1]{a(#1)}
\newcommand{\SToptangles}[1]{\beta(#1)}
\newcommand{\STsize}[1]{|#1|}
\newcommand{\STdeg}{\mathrm{deg}}
\newcommand{\STgroup}[1]{\texttt{#1}}
\newcommand{\STterms}{P}
\newcommand{\STvterms}{\tilde{\STterms}}
\newcommand{\STpath}{\Pi}
\newcommand{\STreqs}{Q}
\newcommand{\STverts}{N}
\newcommand{\STrefine}{\rho}
\newcommand{\STpivots}{p}
\newcommand{\STmset}{M}
\newcommand{\STv}{v_0}
\newcommand{\STplen}[1]{|#1|}
\newcommand{\STt}{t}
\newcommand{\STs}{s}
\newcommand{\STturns}[1]{\STt(#1)}
\newcommand{\STstraight}[1]{\STs(#1)}

\graphicspath{{./figures/}}


\title{Optimal Steiner Trees under the Hexagonal Metric}
\author{Matthias Artmann}{Paderborn University}{}{}{}
\author{Quentin Bramas}{ICUBE, University of Strasbourg, CNRS}{bramas@unistra.fr}{https://orcid.org/0000-0003-0612-5616}{}
\author{Jeremie Chalopin}{CNRS, Aix-Marseille université}{}{}{}
\author{Tim Ophelders}{TU Eindhoven, the Netherlands}{t.a.e.ophelders@tue.nl}{https://orcid.org/0000-0002-9570-024X}{partially supported by the Dutch Research Council (NWO) under project no.\ VI.Vidi.243.236.}
\author{Tom Peters}{TU Eindhoven, The Netherlands}{t.peters1@tue.nl}{https://orcid.org/0000-0002-2702-7532}{}
\author{Rodrigo Silveira}{Universitat Politècnica de Catalunya}{}{}{}
\author{Bettina Speckmann}{TU Eindhoven, The Netherlands}{https://orcid.org/0000-0002-8514-7858}{}{}

\authorrunning{M. Artmann, Q. Bramas, J. Chalopin, T. Ophelders, T. Peters, R. Silveira, and B. Speckmann}
\Copyright{M. Artmann, Q. Bramas, J. Chalopin, T. Ophelders, T. Peters, R. Silveira, and B. Speckmann}

\begin{document}
\maketitle
\begin{abstract}
    The Steiner tree problem asks to connect a given set of $n$ terminals with the shortest possible tree. In this paper we study the setting where the edges of the tree are polygonal lines that are restricted to use $\lambda$ uniform orientations. 
    The Steiner tree problem in uniform orientation metrics is NP-hard for every $\lambda \geq 2$. For $\lambda \geq 3$ it is weakly NP-hard under the added condition that the terminals lie on two \emph{parallel} lines that are \emph{not aligned} with one of the orientations. The rectilinear case with $\lambda = 2$ can be solved in linear time for any two parallel lines. For $\lambda \geq 4$ the NP-hardness construction extends to the case that the parallel lines are aligned with one of the orientations. In this paper we close the last remaining gap in this complexity landscape: for $\lambda = 3$ we present an $O(n^3\log n)$-time algorithm for the case that the terminals lie on the boundary of a convex hexagon whose sides are parallel to the three orientations. In addition, we show that Steiner trees which lie on the hexagonal grid need no sharp turns.
\end{abstract}

\section{Introduction}
Given a set $P$ of $n$ points in the plane, the \emph{terminals}, the Steiner tree problem asks for a shortest network that connects $P$. This network is necessarily a tree and its interior vertices 
are called \emph{Steiner points}.
The Steiner tree problem under the Euclidean or rectilinear metric has been known to be NP-hard for almost fifty years~\cite{GareyGrahamJohnson1977,GareyJohnson1977}. 
Identifying conditions under which the Steiner tree problem becomes tractable has been, and remains, an active line of research. 
Many settings and variants have been considered and the literature is vast; we refer to the survey by Brazil and Zachariasen~\cite{BrazilZachariasen2015Book} for a full account of the rich history of this problem.

In this paper we study the setting where the edges of the tree are polygonal lines that are restricted to use $\lambda$ uniform orientations: the \emph{uniform orientation Steiner tree problem}~\cite{sarrafzadeh1992hierarchical}.
The orientations are given by a set of angles $j\omega$, for $j\in\{0,\dots,\lambda-1\}$ and $\omega = \pi/\lambda$. This problem is equivalent to the Steiner tree problem under (uniform) \emph{orientation metrics}: metrics where the unit ball is a regular $2 \lambda$-polygon. The Euclidean and rectilinear metrics correspond to $\lambda=\infty$ and $\lambda = 2$, respectively. The uniform orientation Steiner tree problem is known to be NP-hard for every $\lambda \geq 2$~\cite{brazil2014uniform,GareyJohnson1977}.

Given such overwhelming evidence of computational hardness, research naturally turned to special cases, in particular, terminals that lie on grids or on parallel lines. And,  indeed, for the rectilinear metric ($\lambda=2$) there is a linear time algorithm when all terminals lie on a rectangle~\cite{cohoon2002optimal}. However, for $\lambda \geq 3$ the problem is weakly NP-hard (by reduction from {\sc SubsetSum}) even if the terminals lie on two \emph{parallel lines} that are \emph{not aligned} with one of the orientations~\cite{brazil2014uniform}. For $\lambda \geq 4$ the NP-hardness construction extends to the case that the parallel lines are aligned with one of the orientations~\cite{bramasNPcompletness,brazil2014uniform}. Hence only one case remains: $\lambda = 3$ and the terminals lie on two parallel lines which are parallel to one of the orientations.

In this setting one might be tempted to use a version of a Hanan grid. The \emph{Hanan grid theorem} states for $\lambda=2$ that there is always an optimal Steiner tree such that all Steiner vertices lie on the orthogonal grid induced by the terminals~\cite{hanan1966steiner}. Unfortunately,  this property fails for higher $\lambda$: Sarrafzadeh and Wong~\cite{sarrafzadeh1992hierarchical} describe an example for $\lambda=3$ where the optimal solution requires a Steiner point that does not lie on the Hanan grid. Lee and Shen~\cite{lee1996steiner} considered an iterated version of the Hanan grid, which uses the vertices of the original Hanan grid to induce additional lines whose intersections in turn induce more lines, etc. They prove that for any $\lambda$, the Steiner points lie in the first $n-2$ generations of intersection points. Yan, Albrecht, Young, and Wong~\cite{yan1997steiner} proved that the number of generations is only $\lceil (n-2)/2 \rceil$ for $\lambda=3$; Lin and Xue~\cite{lin1998steiner} confirmed this bound for $\lambda=4$. The resulting iterated Hanan grid still has doubly-exponential complexity for $\lambda=3$.

Another option is to restrict ourselves to terminals that lie on a regular grid in the first place, specifically, the hexagonal grid. The \emph{grid variants} of the Steiner tree problem also restricts the edges to lie on the grid. All grid variants of the Steiner tree problem can be seen as an instance of the \emph{graph variant} of the Steiner tree problem. Here, the input is an edge weighted graph $G=(V,E)$. The terminals $P \subseteq V$ are a subset of the vertices $V$ and a minimal Steiner tree is a minimum-length subtree of $G$ that contains all terminals. The graph Steiner tree problem belongs to the 21 problems shown NP-hard in the seminal paper by Karp~\cite{Karp1972Reducibility}. However, if the graph is planar and the terminals lie on the boundary of only a constant number of faces, then a polynomial time algorithm exists~\cite{EricksonMV1987}.

The hexagonal grid is a planar graph. Hence, if the terminals lie on the outer face of a grid of polynomial complexity, then the result by Erickson, Monma, and Veinott~\cite{EricksonMV1987} implies a polynomial time algorithm. However, the running time in this case depends not only on the number of terminals but also on their distance within the grid, and hence the complexity of the subgrid we need to consider. That is, we obtain a pseudo-polynomial time algorithm in the number of terminals and the size of their encoding; this matches the weak NP-hardness results mentioned above.

\subparagraph{Contributions.} In this paper we present a strongly polynomial time algorithm for the Steiner tree problem under the hexagonal metric when all terminals lie on the boundary of a convex hexagon. Specifically, in Section~\ref{sec:algorithm} we prove:

\begin{restatable}{theorem}{minimumsteinertree}
\label{thm:rational-algo}
    Let $P$ be a set of $n$~terminals with rational grid-coordinates on the boundary of an axis-aligned hexagon~$D$. Let $M$ be the least common multiple of the denominators of~$P$.
    On a word RAM whose words can hold $n$ and the input numerators and denominators, we can compute a minimum Steiner tree on~$P$ under the $\lambda=3$ metric in $O(n^3\log(nM))$ time.
\end{restatable}

\noindent
With this theorem we close the last remaining gap in the complexity landscape of the uniform orientation Steiner tree problem. For clarity of exposition, we first prove Theorem~\ref{thm:grid-algo} which argues that we can compute a minimum grid Steiner tree in $O(n^3\log n)$ time when all terminals lie on the vertices of the triangular grid. The proof of Theorem~\ref{thm:rational-algo} then shows that the same algorithm also works for terminals with rational coordinates. 
Our approach exploits a structural property of minimum Steiner trees on the triangular grid with terminals on an axis-aligned hexagon. In this setting there exists a canonical minimum Steiner tree that consists of a \emph{spine} (an $x$-monotone path connecting the leftmost and rightmost terminals) and connections from the terminals on the top and on the bottom of the hexagon to this spine. Our algorithm is a dynamic program over strategically selected subsets of the possible spines.

In Section~\ref{sec:angle-theorem} we prove a second structural property of grid Steiner trees for $\lambda=3$: minimum Steiner trees in triangular grids do not need sharp turns, that is, they do not need $60^\circ$ angles at their Steiner vertices.

\section{Preliminaries and notation}

    Define three axes in $\R^2$: the $x$-axis, the up-axis, and the down-axis, respectively at $0^\circ$, $60^\circ$, and $-60^\circ$ from the positive $x$-axis.
    Let $D$ be the convex polygonal domain whose sides are six segments $(D_c)_{c=0}^5$, where $D_c$ makes an angle of $(c-1)\cdot 60^\circ$ with the positive $x$-axis, so that $D_0\cup D_1\cup D_2$ is the bottom boundary of $D$, and $D_3\cup D_4\cup D_5$ is the top boundary of $D$.
    If all segments have positive length, $D$ will be a hexagon.
    Endow $D$ with the metric $d$ induced by the regular hexagonal norm ball with axis-parallel sides.
    Let $\pi(p, q)$ be the shortest path from $p$ to $q$ in $D$ under the metric $d$. Similarly, for a point $p$ and a line segment~$s$, let $\pi(p, s)$ be the shortest path in $D$ from $p$ to any point $q\in s$ under the metric $d$.
    
    A \emph{Steiner tree} on a set of points $P$ (called \emph{terminals}) is a tree embedded in $D$ that contains all points in $P$.
    A \emph{minimum Steiner tree} is a Steiner tree of minimum length (measured under the metric $d$).
    We say that the \emph{Steiner vertices} of a Steiner tree are the vertices of the tree that do not coincide with $P$. Steiner vertices have degree at least $3$.
    Let $G$ be a triangular grid with unit edges parallel to the three axes (\hexlegs[black,line width=.4pt]{0,60,120,180,240,300}), clipped to the domain $D$.
    If all terminals in $P$ are vertices of~$G$, then we consider a \emph{grid Steiner tree} on~$P$ to be a subgraph of $G$ that is a Steiner tree on~$P$.
    A \emph{minimum grid Steiner tree} is one of minimum length.
    Define $\ell(P)$ to be the length of a minimum grid Steiner tree on a set of points $P$ and let $|S|$ be the length of a tree $S$.

    For ease of exposition, we will first show our algorithm only for grid Steiner trees. We will then generalize this result to normal minimal Steiner trees.

    Recall that computing $\ell(P)$ is NP-hard even if all terminals lie on two vertical lines~\cite{brazil2014uniform}.
    Instead, let $P=\{p_1,\dots,p_n\}$ be a set of $n$ points on the boundary of $D$, ordered counter-clockwise.
    Our goal is to compute $\ell(P)$.
    We only consider the case where $D$ has positive area, since if the area of $D$ is $0$, the solution is trivial.
    Also, assume that each side of $D$ contains at least one terminal (otherwise we can shrink $D$).

    Let $T\subseteq P$ be the terminals on one of the three top sides of $D$, and $B=P\setminus T$, so $|T|+|B|=|P|=n$.
    Label the terminals of $T$ by $t_1,\dots,t_{|T|}$ from left to right, and the terminals of $B$ by $b_1,\dots,b_{|B|}$ from left to right.
    We call a terminal in $T$ a \emph{top} terminal, and a terminal in $B$ a \emph{bottom} terminal.
    Denote $T[i,i']=\{t_i,\dots,t_{i'}\}$, $B[j,j']=\{b_j,\dots,b_{j'}\}$, and $P[k,k']=\{p_k,\dots,p_{k'}\}$.

    Between any two leaves in a tree there exists a unique path. We will show that there exists a minimum Steiner tree for which the unique shortest path from one of the leftmost terminals to one of the rightmost terminals is monotone in the $x$-axis. This \emph{spine} splits the tree in two and gives us enough structure to create an algorithm.
    
\begin{figure}
        \centering
        \includegraphics{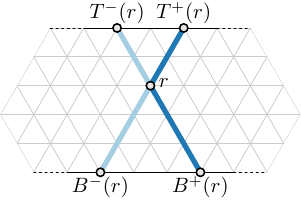}
        \caption{\label{fig:rays} A point $r$ with $r^+$ (dark) and $r^-$ (light). The intersections with
        ~$D$ are also labeled.}
    \end{figure}

    For a point $r$, let its \emph{right (left) rays} be the two rays parallel to $D_2$ and $D_3$ to the right (left) of $r$. Let the left and right rays be represented by $r^-$ and $r^+$ respectively. For a point~$x$, let $B^+(x)$ be the intersection between $x^+$ and the bottom boundary of $D$, and $B^-(x)$ the intersection between $x^-$ and the bottom boundary of $D$. Similarly, let $T^+(x)$ ($T^-(x)$) be the intersection between $x^+$ ($x^-$) and the top boundary of $D$, see Figure~\ref{fig:rays}.

    We will first prove the following lemma.
\begin{figure}
    \centering
    \includegraphics{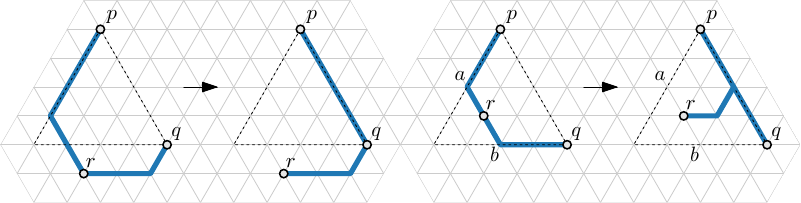}
    \caption{\label{fig:shortcut}For a segment $s = (p, q)$, $|\pi(p, q)| + |\pi(r, s)| \leq |\pi(p, r)| + |\pi(r, q)|$ both when $r$ lies inside the equilateral triangle made by $p$ and $q$ (left) and when $r$ lies outside (right).}
\end{figure}

\begin{restatable}{lemma}{shortcut}\label{lem:shortcut-path}
    Let $p$ and $q$ be two points such that line segment $s = (p, q)$ is parallel to a side of $D$. For any point $r$, we have $|\pi(p, q)| + |\pi(r, s)| \leq |\pi(p, r)| + |\pi(r, q)|$.
\end{restatable}
\begin{proof}
    Consider the two smallest equilateral triangles containing $p$ and $q$.
    If $r$ lies outside both of these triangles, then $|\pi(p, q)| < |\pi(p, r)|$ or $|\pi(p, q)| < |\pi(q, r)|$, depending on which side of the equilateral triangle $r$ lies on, see Figure~\ref{fig:shortcut} (left). In the first case, $|\pi(p, r)| + |\pi(r, q)| > |\pi(p, q)| + |\pi(r, q)| = |\pi(p, q)| + |\pi(r, s)|$. Similarly, in the second case $|\pi(p, r)| + |\pi(r, q)| > |\pi(p, r)| + |\pi(p, q)| = |\pi(r, s)| + |\pi(p, q)|$. In both cases the inequality holds.

    The case remains where $r$ lies inside one of the equilateral triangles created by $p$ and $q$. We can make it such that the paths $\pi(p, r)$ and $\pi(r, q)$ form an isosceles trapezoid $pabq$, with $\pi(p, q)$ being the long edge of the trapezoid, see Figure~\ref{fig:shortcut} (right).
    Now $\pi(p, r) + \pi(r, q) = \pi(p, a) + \pi(a, b) + \pi(b, q)$. Moreover, $|\pi(p, a)| + |\pi(a, b)| = |\pi(p, q)|$ and $|\pi(b, q)| = |\pi(r, s)|$. Hence, $|\pi(p, q)| + |\pi(r, s)| = |\pi(p, r)| + |\pi(r, q)|$, proving the lemma.
\end{proof}

    For a Steiner tree $S$ on $P$, let the \emph{potential spines} be the four unique paths in $S$ from $t_1$ and $b_1$ to both $t_{|T|}$ and $b_{|B|}$.
    For all four of these potential spines, a path in $D$ connecting a top and a bottom terminal must intersect the potential spine. In particular, for any $t_i$ and $b_j$, the path from $t_i$ to $b_j$ in $S$ intersects it.
    We will now show that there exists a minimal Steiner tree where at least one of the potential spines is $x$-monotone.
    
\begin{lemma}\label{lem:monotone-spine}
    There is a minimum Steiner tree $S$ for which 
    one of the potential spines is $x$-monotone.
\end{lemma}
\begin{proof}
    Let one of the potential spines be called $\sigma_S$.
    For a contradiction, assume that $\sigma_S$ is not $x$-monotone.
    There are two cases. Either there exists a vertex $v$ that is incident to two edges in the negative $x$ direction, or $\sigma_S$ starts with an edge to the left.
    In the first case, let $v$ be the leftmost vertex of $\sigma_S$ that is incident to two edges in the negative $x$ direction and let $v_x$ be its $x$ coordinate. Without loss of generality, let $S$ be the optimal Steiner tree such that $\sigma_S$ backtracks minimally (in the $x$-coordinate) and that $v_x$ is minimized. If $v$ is incident to a horizontal edge in $\sigma_S$, then $\sigma_S$ makes a $60^\circ$ corner at $v$ (\angG~or \angGf). By flipping this angle (to \angL~or \angLf), we either reduce $v_x$ or the amount of backtracking that $\sigma_S$ does, contradicting our assumption. Hence, $\sigma_S$ makes a $120^\circ$ corner at $v$. If $v$ is incident to only edges of $\sigma_S$ then we can again flip this angle (\angGT~to \angLT), reducing $v_x$. Similarly, we can flip the angle if $v$ is incident to a horizontal edge to the left of $v$ (\hexlegsx[blueDark,line width=3pt]{180/blueLight,-120/{},120/{}} to \hexlegsx[blueDark,line width=3pt]{0/blueLight,-60/{},60/{}}). In both cases we reduce $v_x$, which is a contradiction. So $v$ is incident to a $120^\circ$ corner on $\sigma_S$, $v$ is incident to edges not on $\sigma_S$, and these edges lie to the right of $v$ (\hexlegsx[blueDark,line width=3pt]{0/blueLight,60/blueLight,-60/blueLight,-120/{},120/{}}).

    Because $\sigma_S$ goes from the leftmost to the rightmost terminal on $S$, it separates the top and bottom terminals. Hence, the edges incident to $v$ not on $\sigma_S$ connect to a range of terminals that lie either all on the bottom, or all on the top boundary. Without increasing the length of $S$, we can connect $\sigma_S$ to these terminals without branching from $v$, but branching instead from the neighbor of $v$ on $\sigma_S$ that lies closer to the boundary that contains the terminals (since $\sigma_S$ around $v$ makes a $120^\circ$ corner and looks like~\angGT), see Figure~\ref{fig:monotone-spine}. Once this is done, $v$ is no longer incident to edges not on $\sigma_S$, and we can again flip the angle (\angGT~to \angLT), reducing~$v_x$. This is a contradiction, and hence such a $v$ does not exist.

    \begin{figure}
        \centering
        \includegraphics{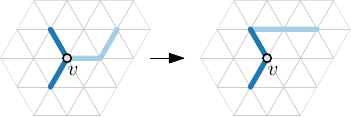}
        \caption{\label{fig:monotone-spine} When $v$ is incident to edges (light blue) not on $\sigma_S$ (dark blue), we can move the attachment point without increasing $|S|$.}
    \end{figure}
    
    The remaining case is that $\sigma_S$ goes directly left as its first edge. Without loss of generality, let $\sigma_S$ start at $t_1$. The other case is symmetric. The $x$-coordinate of $b_1$ needs to be at least as big as the $x$-coordinate of $t_1$. If $\sigma_S$ goes through $b_1$, it must be the case that $\sigma_S$ is $x$-monotone between $b_1$ and its endpoint. Hence, the potential spine between $b_1$ and its endpoint is $x$-monotone.

    If $\sigma_S$ does not go through $b_1$, then consider the point $a$ on $\sigma_S$ closest to $b_1$ (along $S$). Let~$a'$ be the point where $t_1^+$ intersects $\sigma_S$. If $a$ lies after $a'$ on $S$, we can reroute $S$ such that $\sigma_S$ goes from $t_1$ to $a$ directly and connect $a'$ to this segment via a shortest path. This does not increase the length of $S$ by Lemma~\ref{lem:shortcut-path}. Now $\sigma_S$ is $x$-monotone.
\end{proof}

\begin{figure}[b]
        \centering
        \includegraphics{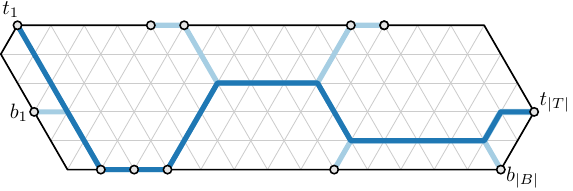}
        \caption{\label{fig:spine-clusters}A minimum Steiner tree divided into its spine (dark blue), two top clusters and three bottom clusters (light blue).
        }
    \end{figure}

    Let a Steiner tree that has an $x$-monotone potential spine be called \emph{spine-monotone}. We call the largest $x$-monotone potential spine the \emph{spine}~$\sigma_S$ of $S$.
    Define the \emph{anchor} $a_S(p)$ of a terminal $p$ to be the point on $\sigma_S$ closest to $p$ (along $S$).
    For a point $a\in\sigma_S$, denote by $P_S(a)=\{p\in P\mid a_S(p)=a\}\subseteq P$ the set of terminals that have $a$ as their anchor.
    Define $T_S(a)=P_S(a)\cap T$ and $B_S(a)=P_S(a)\cap B$.
    Call $a$ a \emph{top (resp. bottom) anchor} if $T_S(a)$ (resp. $B_S(a)$) is nonempty.
    Denote by $A_S$ the set of anchors of $S$, and $A_S^T$ and $A_S^B\subseteq A_S$ the set of top and bottom anchors, respectively.
    For $a\in A_S$, we call $P_S(a)$ a \emph{cluster}.
    For $a\in A_S^T$ (resp. $A_S^B$), we call $T_S(a)$ (or $B_S(a)$) a \emph{top (resp. bottom) cluster}, see Figure~\ref{fig:spine-clusters}.

\section{Minimum Steiner trees under the \texorpdfstring{$\lambda=3$}{λ=3} metric}\label{sec:algorithm}

To calculate a minimum Steiner tree on a given set of terminals~$P$, we will use dynamic programming. We will construct several subproblems, i.e., construct a tree on a subset of $P$, and show that if we know the optimal solution for a smaller subproblem, then we can also calculate the optimal solution for a larger subproblem.

Consider the \emph{subproblem} of finding an optimal Steiner tree on $T[i, |T|]$, $B[j,|B|]$, ($i\leq|T|+1$ and $j\leq|B|+1$) and some point $r$, denoted with the tuple $(r, i, j)$. We call $r$ the \emph{root} of this subproblem (and the root of the resulting Steiner tree on $(r, i, j)$).
Let a \emph{prefix tree} on $(r, i, j)$, be a Steiner tree on $T[1,i-1] \cup B[1,j-1] \cup \{r\}$ that is rooted at $r$.
We say a prefix tree $S$ on $(r, i, j)$ has an \emph{optimal continuation} if there exists a spine-monotone tree~$F$ spanning $T[i,|T|] \cup B[j, |B|] \cup \{r\}$ such that
$S\cap F = \{r\}$, $|S\cup F| = \ell(P)$, and $S\cap F$ is spine-monotone, i.e. there exists a continuation of $S$ that connects at $r$ such that the result is spine-monotone and optimal on the complete set of terminals $P$.
Note that if a prefix tree~$S$ on $(r, |T| + 1, |B| + 1)$ has an optimal continuation, then $S$ is an optimal Steiner tree on $P$.
We call such a subproblem \emph{final}, and we call the terminals of $T[i,|T|]\cup B[j,|B|]$ \emph{pending}.

Given a subproblem $(r, i, j)$, we say that it is an \emph{empty wedge} subproblem if either:
\begin{itemize}
    \item $r$ lies on the top boundary of $D$ and $t_i$ lies strictly right of $r$; or
    \item $r$ lies on the bottom boundary of $D$ and $b_j$ lies strictly right of $r$; or
    \item $r$ lies on the inside of $D$ and $t_i$ and $b_j$ lie right of or on $T^+(r)$ and $B^+(r)$ respectively.
\end{itemize}
When no top (resp.\ bottom) terminal is pending, the condition on~$t_i$ (resp.~$b_j$) holds vacuously.
    
Let $S$ be a prefix tree on a subproblem $(r, i, j)$ with an optimal continuation $F$. We define its spine $\sigma_F = \sigma_{S\cup F} \cap F$ and we say $F$ is \emph{top (bottom) boundary-going} if $\sigma_F$ touches the top (bottom) boundary of $D$ in between its first and second anchor counting from $r$.
    
We present a procedure, that takes an empty wedge subproblem $(r, i, j)$ and its prefix tree~$S$, and gives a set of new empty wedge subproblems $R \in D \times \{1, \ldots, |T|+1\} \times \{1, \ldots, |B|+1\}$ with a corresponding prefix tree $S'\supset S$. 
We will do a dynamic program over these subproblems.

We will show that if $S$ on $(r, i, j)$ has an optimal continuation, then at least one of the subproblems $(r', i', j')\in R$ with its corresponding $S'$ will have an optimal continuation. Furthermore we show that eventually the prefix tree for $(r, |T| + 1, |B| + 1)$ will be calculated such that it has an optimal continuation. Then its prefix is an optimal Steiner tree on $P$.

\bigskip

First we define the procedure to calculate $R$ and the corresponding prefix trees, given a prefix tree $S$ on an empty wedge subproblem $(r, i, j)$.
If $(r,i,j)$ is final, $R=\emptyset$.
If $r$ does not lie on the top boundary, let $r_t$ be the intersection between the horizontal ray to the right of $r$ and $t_i^-$. If no such intersection exist, let $r_t = r$. If $r$ does lie on the top boundary, let $r_t = r$. Similarly, let $r_b$ be the intersection between the horizontal ray to the right of $r$ and $b_j^-$ if $r$ does not lie on the bottom boundary. Again if no such intersection exists or $r$ lies on the bottom boundary, let $r_b = r$.
Let $r_l$ be the leftmost of the points $r_t$ and $r_b$ and let $r_r$ be the rightmost of the two, breaking ties arbitrarily.
To \emph{attach} a bottom cluster $B[j,k]$ to a point~$a$, we add the boundary path from $b_j$ to~$b_k$ and a shortest path from~$a$ to the point of this boundary path closest to $B^+(a)$ (symmetrically for top clusters).

\begin{figure}
    \centering
    \makebox[\linewidth][c]{\includegraphics{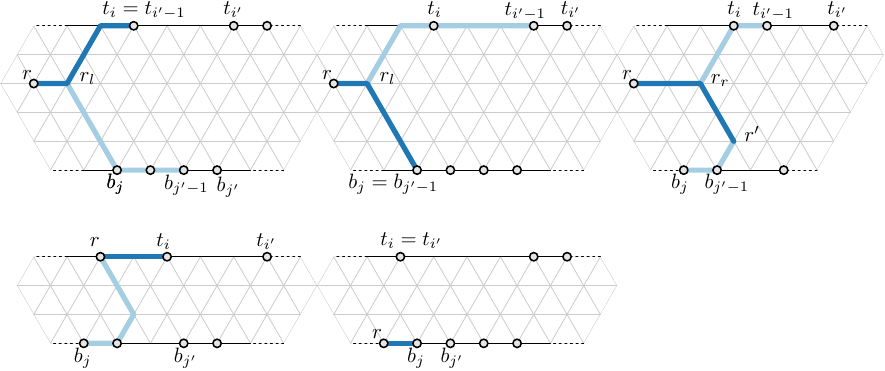}}
    \caption{\label{fig:continuations} Examples of continuations with the spine (dark blue) and clusters (light blue). Left: top continuations. Middle: bottom continuations. Right: staircase continuation.}
\end{figure}

For the first set of subproblems in $R$, called \emph{top continuations}, we create a new prefix tree $S'$ as follows, see also Figure~\ref{fig:continuations} (left). Start with $S$. 
If $j = |B| + 1$, simply attach the top cluster $T[i, |T|]$ to $r$ and we obtain $(r,|T|+1,|B|+1)$. Otherwise, add $\pi(r, r_l)$ and $\pi(r_l, T^+(r_l)) $ to $S'$. Let $i'$ be such that $t_{i' - 1}$ is the leftmost top terminal right of or on $T^+(r)$ (if there is no such terminal, we do not add top continuations to $R$).
Then also add $\pi(T^+(r_l), t_{i'-1})$ to $S'$. Let $t_{i'-1}$ be the new root $r'$. Lastly, if $t_{i'-1}$ is not $t_i$ (this is possible if $r$ is a bottom boundary root and $t_i$ is on the left of $T^+(r)$), also add the cluster $T[i, i'-2]$ to $S'$ by adding $\pi(t_i, t_{i'-1})$.
We create a prefix tree $S'$ and a subproblem $(r', i', j')$ for each $j'$, $j\leq j'\leq |B|+1$.
To extend $S'$ to include the terminals $B[j,j'-1]$, we attach the bottom cluster $B[j, j'-1]$ to $r_l$ as described above (unless $j'=j$). Since $r'$ lies on the boundary, it is easy to see all of the top continuations are empty wedge subproblems.
Identically but mirrored, we add \emph{bottom continuations} to $R$, see again Figure~\ref{fig:continuations} (middle).

Lastly, we also add a single \emph{staircase continuation} to $R$ as follows, see Figure~\ref{fig:continuations}.
Again we create $S'$ from $S$ by adding line segments. First, add $\pi(r, r_r)$. Then, which tree and which subproblem we create depends on which of the terminals generated $r_r$. If $r_r = r_t$, we do the following. The other case is symmetrically mirrored. 

Pick $j'$ such that $b_{j'-1}$ is the rightmost bottom terminal strictly left of $B^+(r_r)$. This implies that $j' > j$, since $r_r$ was created by the top terminal $t_i$. Let the new root $r'$ be the intersection between $r_r^+$ and $b_{j'-1}^+$. We add $\pi(r_r, r')$ and $\pi(b_{j'-1}, r')$ to $S'$. Moreover, we add $\pi(b_j, b_{j'-1})$ to $S'$. Lastly, we select $i'$ such that $t_{i'-1}$ is the rightmost top terminal strictly left of $T^+(r')$. Again, we know that $i' > i$ because $r_t$ was right of $r_b$. We add a cluster covering $T[i, i'-1]$ by adding $\pi(r_r, t_i)$ and $\pi(t_i, t_{i'-1})$ to $S'$. Since $i'$ and $j'$ are chosen such that they are the first terminal right of or on $r'^+$, the staircase continuation is also an empty wedge subproblem.
If $r$ lies on the top (resp.~bottom) boundary, we take $r_r=r$ and go down (resp.~up) from~$r$. The staircase continuation is only created if $b_{j'-1}$ (resp.~$t_{i'-1}$) exists, is pending, and lies strictly right of $B^-(r_r)$ (resp.~$T^-(r_r)$), and the two rays defining~$r'$ meet in the interior of~$D$. If no pending top terminal lies strictly left of~$T^+(r')$, then $i'=i$ and no top cluster is added.

Our algorithm now works as follows. We create a priority queue~$Q$ containing subproblems, with the $x$-coordinate of the root as the key, breaking ties by smaller $i+j$. Furthermore, we create a table~$U$ that for each subproblem stores the smallest calculated prefix tree up to now.
We start our dynamic program with two subproblems in $Q$: $(t_1,1,1)$ and $(b_1,1,1)$, with the prefix trees $\{t_1\}$ and $\{b_1\}$.
Both of these subproblems are empty wedge subproblems.
Now we repeatedly grab the subproblem~$s$ in $Q$ with smallest key. For $s$, we calculate the set $R$ and the corresponding prefix trees. For each subproblem $s\in R$, we check if the calculated prefix tree is shorter than the one stored in $U$. If it is, we replace it. If $s$ is not in~$Q$, we add it to~$Q$.

Each generated continuation increases $i$ or $j$ and does not decrease the $x$-coordinate of the root. Hence, the entry of a subproblem does not change after it is removed from~$Q$. Eventually we do not add any continuations to $Q$ anymore and the algorithm terminates. At that point, we take all prefix trees of subproblems~$(r, |T| + 1, |B| + 1)$ that are stored in $U$. The shortest one is a minimal Steiner tree.

\subparagraph{Running time.} The boundary continuations only generate a root at a terminal. For each of these continuations, there is only a choice of $i$ (for a root on the bottom boundary) or $j$ (for a root on the top boundary), creating $O(n^2)$ boundary continuations.
Given a root on the boundary and an $i$, $j$ pair, only one staircase root is generated. Furthermore, each staircase root can generate only a single other staircase root. Each staircase root advances both $i$ and $j$, and hence each root on the boundary can only generate $O(n)$ staircase roots.
Combined, this means that in total there are $O(n^3)$ subproblems with corresponding prefix trees. Adding each of these to the queue and popping it when it is the smallest takes $O(\log n)$ time, making the algorithm run in $O(n^3 \log n)$ time.

\subsection{Proof of correctness}
We will show that if a prefix tree $S$ on a subproblem $(r, i, j)$ has an optimal continuation, then one of the bottom continuations, top continuations, or the staircase continuation also has an optimal continuation. Because there exists a spine-monotone minimal Steiner tree whose spine starts at either $b_1$ or $t_1$ by Lemma~\ref{lem:monotone-spine}, either $(t_1,1,1)$ or $(b_1,1,1)$ has an optimal continuation that is spine-monotone.
Combined, this means that eventually we calculate the prefix tree for a subproblem $(r, |T| + 1, |B| + 1)$ with an optimal continuation. This prefix tree will be a minimal Steiner tree. The only thing left to prove is that for an empty wedge subproblem with an optimal continuation, at least one of the calculated continuations also has an optimal continuation~$F$. We will do so when $F$ is boundary-going (Lemma~\ref{lem:boundary-continuation}) as well as when no $F$ is boundary-going (Lemma~\ref{lem:staircase-continuation}).

Although the figures show terminals only on the top and bottom horizontal boundaries, the proofs apply to terminals anywhere on the boundary of $D$.

\begin{lemma}\label{lem:boundary-continuation}
    Let $S$ be a prefix tree on an empty wedge subproblem $(r, i, j)$ with pending top and bottom terminals. For $S$ on $(r, i, j)$, let there exist a boundary-going optimal continuation $F$.
    Then one of the top or bottom continuations itself also has an optimal continuation.
\end{lemma}
\begin{proof}
Assume $F$ is bottom boundary-going. The top case is symmetric.
Among all bottom boundary-going optimal continuations, let $F$ be one whose spine $\sigma_F$ is rightmost, i.e. highest sum of $x$-coordinates of the edges.

The spine $\sigma_F$ cannot hit the bottom boundary and leave it again without touching a bottom terminal, as otherwise $\sigma_F$ can be shortened or be made more rightmost (see Figure~\ref{fig:boundary-going}).
Hence there exists a leftmost pending bottom terminal~$r' = b_{j'-1}$ right of or on $B^+(r)$, which is the new root of all bottom continuations, and $r'$ lies on $\sigma_F$.
Note that $r' = b_j$ and $j' = j+1$, unless $r$ is a top root with $b_j$ strictly left of~$B^+(r)$.

    \begin{figure}[H]
        \centering
        \includegraphics{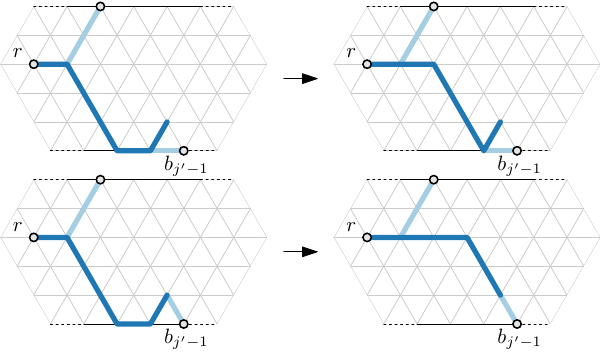}
        \caption{If $b_{j'-1}$ does not lie on $\sigma_F$, then $\sigma_F$ can be made more rightmost without increasing its length (top), or made shorter (bottom).}
        \label{fig:boundary-going}
    \end{figure}

\noindent
Because $F$ is boundary-going, $\sigma_F$ contains at most a single anchor $a$ on the segment from $r$ to where it hits the bottom boundary, and if it exists, $a$ is a top anchor.
If there is another anchor $a'$ between $a$ and $b_{j'-1}$, we can reroute $F$ without increasing its length such that $\sigma_F$ passes $t_i$ and $F$ is top boundary going, see Figure~\ref{fig:two-anchors}. We then process it accordingly.

\begin{figure}[H]
    \centering
    \includegraphics{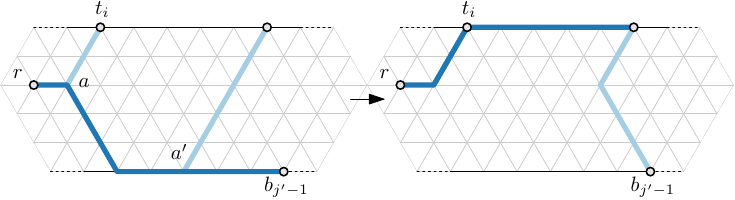}
    \caption{If the segment between $r$ and $r'=b_{j'-1}$ contains two anchors, we can reroute $F$ without increasing its length.}
    \label{fig:two-anchors}
\end{figure}

\noindent
Hence, the segment from $r$ to $r'=b_{j'-1}$ contains at most one anchor.
Let $i'\geq i$ be such that $t_{i'}$ is the leftmost terminal not in this top cluster anchored at $a$. Now we split $F$ on the part left of (and including) $r' = b_{j'-1}$ and the part right of (and including) $r'$, called $\Fleft$ and $\Fright$. Since $F$ is an optimal continuation of $S$ on $(r, i, j)$, $S \cup \Fleft$ is a prefix tree for $(r', i', j')$ with optimal continuation $\Fright$.
\end{proof}

\begin{lemma}\label{lem:staircase-continuation}
    Let $S$ be a prefix tree on an empty wedge subproblem $(r, i, j)$ with pending top and bottom terminals and an optimal continuation. 
    Let there exist no optimal continuation that is boundary-going. Then the staircase continuation also has an optimal continuation.
\end{lemma}
\begin{proof}
    We will show that given a specific optimal continuation $F$ we can modify it such that it follows the staircase continuation.
    Assume without loss of generality, that among all spine-monotone optimal continuations, $F$ is the one that has rightmost $\sigma_F$ and from those the one with rightmost clusters. Let $a$ be the first point $\sigma_F$ bends after $r$, or let $a = r$ if $\sigma_F$ leaves $r$ in a different direction than horizontal.
    Without loss of generality, let $\sigma_F$ go to the bottom after $a$. The other case is symmetric. Then, let $r'$ be the point where $\sigma_F$ bends again. Because $\sigma_F$ is $x$-monotone, and there exists no $F$ that is boundary-going, $\sigma_F$ must turn upright or right from $r'$.
    Now $r'$ must be an anchor, since otherwise $\sigma_F$ is not rightmost or $F$ is not an optimal continuation and can be shortened, see Figure~\ref{fig:staircase-anchor}.
    
    \begin{figure}[H]
        \centering
        \includegraphics{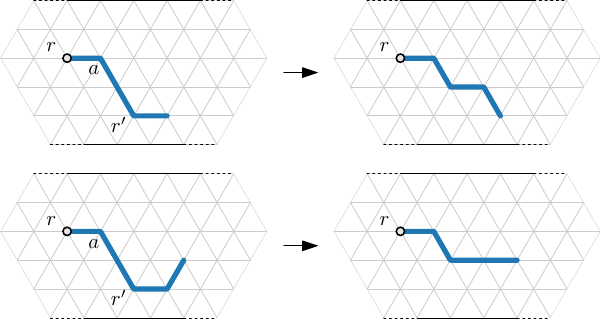}
        \caption{If $r'$ is not an anchor, $\sigma_F$ can be made more rightmost (top), or shorter (bottom).}
        \label{fig:staircase-anchor}
    \end{figure}

    \noindent
    Now we show that $r'$ is an anchor connected to a bottom cluster whose rightmost terminal is $b = B^-(r')$.
    If the cluster from $r'$ goes to the bottom right, then either $\sigma_F$ is not rightmost, or $F$ can be shortened, see Figure~\ref{fig:staircase-bottom-right}. Hence, this cluster must point to the bottom left.

    \begin{figure}[H]
        \centering
        \includegraphics{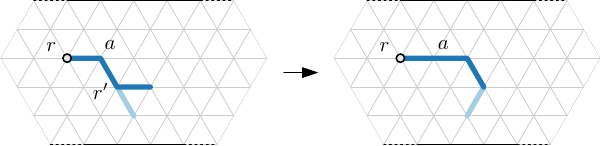}
        \caption{If the cluster anchored at $r'$ goes to the bottom right, $F$ can be made more rightmost.}
        \label{fig:staircase-bottom-right}
    \end{figure}

\noindent
    If $B^-(r')$ does not have a terminal, we have two cases.
    If there are terminals in the cluster to the right of $B^-(r')$, then the cluster anchored at $r'$ was not rightmost.
    Otherwise, if there are no terminals in the cluster to the right of $B^-(r')$, then $\sigma_F$ was not rightmost, see Figure~\ref{fig:staircase-no-terminal}. Hence, $B^-(r')$ is a terminal $b$.

    \begin{figure}[H]
        \centering
        \includegraphics{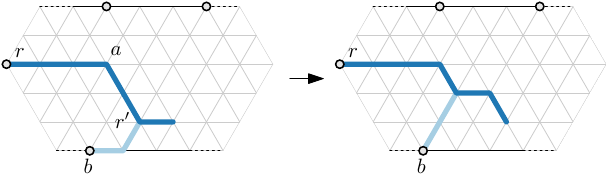}
        \caption{If $B^-(r')$ is not a terminal, then $\sigma_F$ was not rightmost.}
        \label{fig:staircase-no-terminal}
    \end{figure}

\noindent
    Now consider the interval $(T^+(r), T^+(r'))$ on the top boundary. We now prove that either $(i)$ the interval has no terminals and $r$ is a boundary root or $(ii)$ the interval has at least one terminal and $r$ is an interior root.
    First, assume that the interval has no terminals but assume by contradiction that $r$ is an interior root. Then $\sigma_F$ has no anchors between $r$~and~$r'$. Since $b$ lies right of or on $B^+(r)$ (because of the empty wedge property), then there is an optimal continuation that is boundary-going by going directly to the bottom boundary, see Figure~\ref{fig:staircase-boundary-going}. This contradicts that no optimal continuation is boundary-going. Hence, if the interval contains no terminals, $r$ is a boundary root, showing $(i)$.
    
    \begin{figure}[H]
        \centering
        \includegraphics{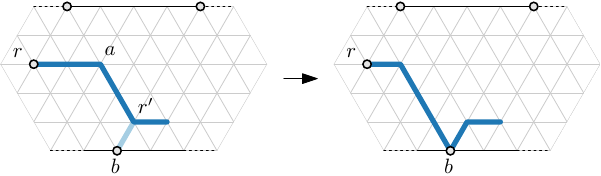}
        \caption{If $(T^+(r), T^+(r'))$ contains no terminals, a boundary-going optimal continuation exists.}
        \label{fig:staircase-boundary-going}
    \end{figure}

    \noindent
    Now assume that the interval $(T^+(r), T^+(r'))$ contains a terminal $t$ and assume by contradiction that $r$ is on the top boundary. If $t$ is connected to an anchor between $r$ and $r'$, then we can reroute $\sigma_F$ with no cost to first reach $t$ and then $r'$. Note that this $\sigma_F$ might not be $x$-monotone anymore, but it still contradicts the assumption that there is no boundary-going continuation. Otherwise $t$ is connected to $F$ after $r'$ and we can replace the path $\pi(a, r')$ by $\pi(a,t)$ to obtain a smaller tree, a contradiction. So, if $(T^+(r), T^+(r'))$ is empty, $r$ must be on the top boundary, see~Figure~\ref{fig:staircase-boundary-going-from-top}. Thus, if $r$ is a boundary root, the interval contains no terminals, proving $(ii)$.
    
    \begin{figure}[H]
        \centering
        \includegraphics{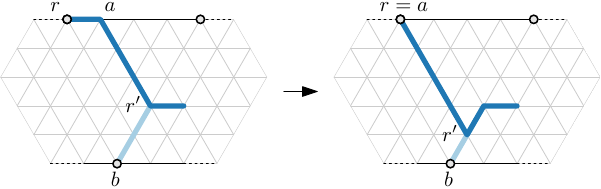}
        \caption{If $(T^+(r), T^+(r'))$ contains no terminals and $r$ is on the top boundary, we can reroute~$F$.}
        \label{fig:staircase-boundary-going-from-top}
    \end{figure}

    \noindent
    Moreover, when $r$ lies on the top boundary, $b$ must lie strictly left of $B^+(r)$: otherwise, rerouting $\sigma_F$ from $r$ to $B^+(r)$, along the bottom boundary to $b$, and up to $r'$ does not increase $|F|$ and yields a bottom boundary-going optimal continuation, a contradiction (see Figure~\ref{fig:staircase-top-ls}). Hence $r^+$ and $b^+$ meet at an interior point $q$, which is the root of the staircase continuation after rerouting as in Figure~\ref{fig:staircase-boundary-going-from-top}.

    \begin{figure}[H]
        \centering
        \includegraphics{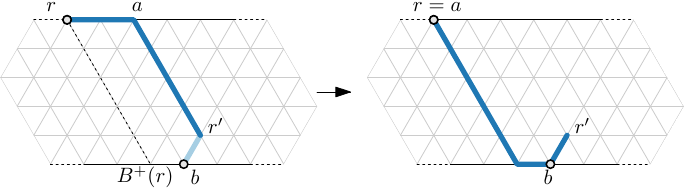}
        \caption{When $r$ is on the top boundary with $b$ right of or on $B^+(r)$, $F$ can be rerouted into a boundary-going continuation.}
        \label{fig:staircase-top-ls}
    \end{figure}

\noindent
   Next, we prove that in case $r$ is an interior root and the interval $(T^+(r), T^+(r'))$ contains at least a terminal $t_i$, then the anchor $a'$ of $t_i$ is equal to $a$. First, we have already shown that if $\sigma_F$ has no anchors between $r$ and $r'$, there is a boundary-going continuation (Figure~\ref{fig:staircase-boundary-going}). Hence, $a'$ lies in between $r$ and $r'$.
    Furthermore, if $a'$ lies after $a$ on $\sigma_F$, then we can reroute the cluster to have the anchor on $a$. Hence, without loss of generality, assume that $a'$ lies between $r$ and $a$ on $\sigma_F$.

    If $t_i$ lies strictly right of $T^+(a)$, then $\sigma_F$ can be made more rightmost, see Figure~\ref{fig:staircase-ti-right}.    This is a contradiction and hence $t_i$ lies left of or on $T^+(a)$.
    
    \begin{figure}[H]
        \centering
        \includegraphics{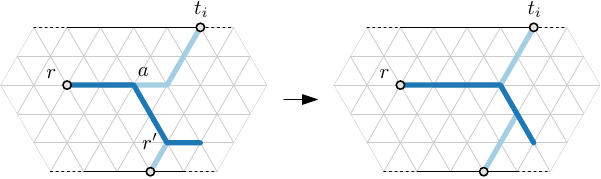}
        \caption{If $t_i$ lies strictly right of $T^+(a)$, then $\sigma_F$ can be made more rightmost.}
        \label{fig:staircase-ti-right}
    \end{figure}

\noindent
    We have shown that all anchors for terminals in $(T^+(r), T^+(r'))$ lie between $r$ and $a$. Suppose for contradiction that there exist at least two anchors $a'$ and $a''$, then either the continuation is not optimal, or there exists a boundary going continuation. Hence, only one such terminal $a'$ exists.
    If $a'$ lies strictly left of $a$, we can reroute the tree by having $\sigma_F$ bend downwards already at $a'$ instead of $a$, see Figure~\ref{fig:staircase-reroute}. This does not increase the length of $F$. We rename $a'$ to be the new $a$. Now in all cases, $a$ is the anchor of $t_i$ and $t_i = T^+(a)$.
    
    \begin{figure}[H]
        \centering
        \includegraphics{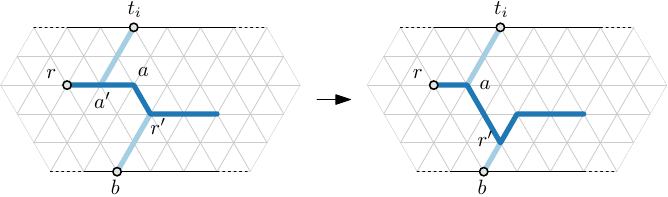}
        \caption{When $a'$ lies left of $a$, we can reroute $\sigma_F$, making the new $a$ the anchor of~$t_i$.}
        \label{fig:staircase-reroute}
    \end{figure}

\noindent
    So for an interior root, we have shown that $T^+(a) = t_i$, which implies $a = r_t$, and $b = b_{j'-1} = B^-(r')$ for some $j'\geq j$, so $r_t = r_r$. This shows that $r'$ is in fact the next root obtained by our staircase continuation.
    
    Now, to prove that $S'$ on $(r', i', j')$ is a prefix tree, it remains to prove that there is no terminal in the interval $(B^-(r') , B^+(r'))$ and that the terminals on the interval $(T^+(r), T^+(r'))$ are part of the same cluster.
    Assume for contradiction that there exists a terminal $b'$ right of $B^-(r')$ and left or on $B^+(r')$. If $b'$ is in the same cluster as $b$, then that cluster was not rightmost, see Figure~\ref{fig:staircase-same-cluster}.
    
    \begin{figure}[H]
        \centering
        \includegraphics{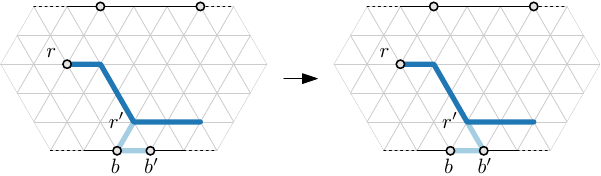}
        \caption{If $b'$ lies in the same cluster as $b$, then that cluster can be made more rightmost.}
        \label{fig:staircase-same-cluster}
    \end{figure}
    \noindent
    If $b'$ is in a different cluster, then the clusters can be merged, making either $F$ shorter or the clusters more rightmost.
    Both cases are a contradiction with our original assumptions, and hence there can be no terminal right of $B^-(r')$ and left of or on $B^+(r')$.

    Again for contradiction, assume there exists a terminal $t'$ that lies left of $T^+(r')$ but in a different cluster than $t_i$. Now in $F$ there must be a path from $t'$ to $r'$. Hence, we can remove the path from $a$ to $r'$ and add the path from $t_i$ to $t'$, making $F$ shorter. This contradicts $F$ being optimal. Hence, no $t'$ left of $T^+(r')$ can be in a different cluster than~$t_i$.
    If a terminal right of or on $B^+(r')$ is part of the same cluster as $b$, then the cluster of $b$ was not rightmost (except if $r'$ lies on the bottom boundary).
    Similarly, no pending bottom terminal in $B[j, j'-1]$ can belong to a bottom cluster anchored at a point $p$ of $\sigma_F$ strictly before $r'$, as rerouting via $b$ strictly shortens $F$ or makes it boundary-going (see Figure~\ref{fig:staircase-extra-cluster}).

    \begin{figure}[H]
        \centering
        \includegraphics{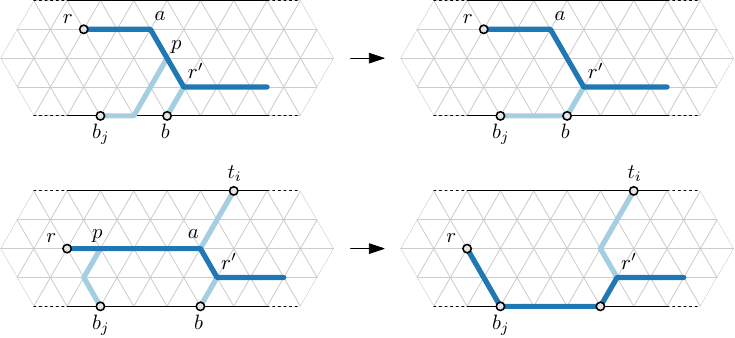}
        \caption{
        If a bottom anchor $p$ exists before $r'$, $F$ can be shortened or made boundary-going.}
        \label{fig:staircase-extra-cluster}
    \end{figure}

\noindent
    If a terminal right of or on $T^+(r')$ is part of the same cluster as $t_i$, then we can shorten~$F$ as follows. After $r'$, $\sigma_F$ must go horizontal, because $F$ is not boundary-going. Consider the next bend $r''$. At $r''$, there must be a path to the top boundary (either a cluster or the spine), since otherwise $F$ can be changed to be boundary-going, and we assume no optimal continuation $F$ is boundary-going. The path from $r'$ to $r''$ can now be removed and replaced with the path along the top boundary. This tree is shorter. We now split $F$ into the part left of (and including) $r'$ and the part right of (and including) $r'$, called $\Fleft$ and $\Fright$. Because~$F$ is an optimal continuation for $S$ on $(r, i, j)$, $S\cup \Fleft$ is a prefix tree for $(r', i', j')$ with an optimal continuation $\Fright$. This pick of $S'$ on $(r', i', j')$ is the staircase continuation when $r_t = r_r$, which has as optimal continuation $\Fright$.

\end{proof}

We are now ready to prove the correctness of our algorithm, which boils down to an induction over the subproblems. At least one of our calculated continuations has itself an optimal continuation: both when an optimal continuation is boundary-going (Lemma~\ref{lem:boundary-continuation}) as well as when no optimal continuation is boundary going (Lemma~\ref{lem:staircase-continuation}).

\begin{restatable}{theorem}{gridalgo}\label{thm:grid-algo}
If the terminals $P$ are vertices of $G$ on the boundary of $D$, then the algorithm returns a minimum grid Steiner tree $S$ on~$P$ in $O(n^3\log n)$ time.
\end{restatable}
\begin{proof}
By Lemma~\ref{lem:monotone-spine}, there is a minimum Steiner tree~$S^*$ on~$P$ with an $x$-monotone potential spine, which starts at $t_1$ or~$b_1$, say at~$t_1$. Then $S^*$ is a spine-monotone optimal continuation of the prefix tree $\{t_1\}$ on the initial subproblem $s_0=(t_1,1,1)$, which is an empty wedge subproblem.

We build a sequence $s_0,s_1,\dots$ of subproblems that are all removed from~$Q$, such that the prefix tree stored for~$s_k$ when it is removed from~$Q$ has an optimal continuation. This holds for~$s_0$. Suppose that it holds for~$s_k=(r,i,j)$, with stored prefix tree $S$ and optimal continuation $F$, and that $s_k$ is not final. When $s_k$ is removed from~$Q$, the algorithm computes the continuations of $s_k$ from $S$. If $s_k$ had a boundary-going optimal continuation, then by Lemma~\ref{lem:boundary-continuation}, one of the computed continuations $s_{k+1}$ itself has an optimal continuation. Otherwise, if $s_k$ had no boundary-going optimal continuations, then by Lemma~\ref{lem:staircase-continuation}, one of the computed continuations $s_{k+1}$ itself has an optimal continuation. In all cases, when $s_k$ is removed from $Q$, at least one of the computed continuations itself has an optimal continuation. As every continuation increases $i+j$ and does not decrease the $x$-coordinate of the root, $s_{k+1}$ is processed at some point.

Since $i+j$ increases along the sequence, it ends with a final subproblem~$s_m$ of the form $(r, |T|+1, |B|+1)$, whose stored prefix tree has length~$\ell(P)$. Because our algorithm checks the prefix tree of all subproblems of that form, the one with minimal length prefix tree is the minimal grid Steiner tree.
\end{proof}

\subsection{Generalizing to the continuous hexagonal metric}\label{sec:continuous}
We now generalize Theorem~\ref{thm:grid-algo} from grid Steiner trees to non-grid Steiner trees.
\begin{lemma}\label{lem:nongrid-algo}
    If the terminals $P$ lie at grid vertices on the boundary of $D$, then the minimum grid Steiner tree $S$ computed by the algorithm of Theorem~\ref{thm:grid-algo} is also a minimum Steiner tree.
\end{lemma}
\begin{proof}
    The iterated Hanan grid on $P$ remains contained in the unit triangular grid.
    By~\cite{yan1997steiner}, it contains a minimum (non-grid) Steiner tree $S^*$, which can be snapped to the grid inside~$D$ without increasing its length.
    Since the result is a grid Steiner tree, and $S$ is a minimum grid Steiner tree, $S$ is at most as long as $S^*$, so $S$ is a minimum (non-grid) Steiner tree.
\end{proof}

\noindent
Next, we show that the results generalize to the setting where the set $P$ of terminals on the boundary of $D$ have rational grid-coordinates.
\minimumsteinertree*
\begin{proof}
    We can compute $M$ and scale all coordinates of $P$ by $M$ in $O(n(1 + \log M))$ time.
    This yields an input to the algorithm of Lemma~\ref{lem:nongrid-algo}, which then outputs an $M$ times scaled copy of a minimum Steiner tree on $P$.
    All numbers it computes are sums of $O(n)$ input coordinates so they fit into $O(1 + \log M)$ words.
    Hence each operation of Lemma~\ref{lem:nongrid-algo} on our scaled input takes $O(1+\log M)$ time. The running time follows.
\end{proof}

\section{Triangular grids do not need sharp turns}\label{sec:angle-theorem}

We now consider the grid Steiner tree problem in the triangular grid $G = (V, E)$ where the terminal set $\STterms \subset V$ is \emph{not} restricted to the boundary of a convex polygonal domain.
A grid Steiner tree $S = (V_S, E_S)$ on $P$ is a subgraph of $G$ that is a Steiner tree on $P$.

It is known that for $\lambda$-geometry with $\lambda = 3$ (not on a grid), minimum Steiner trees where all angles at Steiner points are $120^\circ$ always exist~\cite{BrazilTWZ2006}.
In general Euclidean geometry, $120^\circ$ angles are even forced.
Due to the discrete nature of the triangular grid, these properties do not immediately translate to grid Steiner trees.
In the triangular grid, two consecutive edges incident to the same node always form a $60^\circ$ angle, and it is not obvious if a minimum Steiner tree can always avoid such edge arrangements.

In this section, we show that in minimum grid Steiner trees, $60^\circ$ angles at Steiner vertices can always be avoided.
This section gives an overview of the proof structure.
The full proof, which is surprisingly complex and partially relies on an exhaustive computer search, can be found in Appendix~\ref{sec:app_angle_theorem}.
Let $\STangles{S}$ denote the number of $60^\circ$ angles between edges in $E_S$ occurring at \emph{non-terminals} $v \in V_S \setminus \STterms$.

\begin{restatable}{repeatthm}{angletheorem}\label{thm:angles_main}
    For any finite set of terminals $\STterms \subset V$, there exists a minimum grid Steiner tree $S$ with $\STangles{S} = 0$. Moreover, given an arbitrary minimum Steiner tree $S^*$, we can compute $S$ from $S^*$ in time polynomial in $|S^*|$.
\end{restatable}
In Appendix~\ref{sec:app_angle_theorem}, we prove the following lemma:
\begin{restatable}{repeatlem}{bettertreeslemma}\label{lem:better_trees}
    Let $\STterms$ be a finite set of terminals in $G$ and let $S$ be a finite grid Steiner tree for $\STterms$.
    If $\STangles{S} > 0$, then there exists a grid Steiner tree $S'$ for $\STterms$ such that
    \begin{itemize}
        \item $\STsize{S'} < \STsize{S}$ or
        \item $\STsize{S'} = \STsize{S}$ and $\STangles{S'} < \STangles{S}$.
    \end{itemize}
    Furthermore, $S'$ can be computed from $S$ in time polynomial in $\STsize{S}$.
\end{restatable}
Theorem~\ref{thm:angles_main} then follows from Lemma~\ref{lem:better_trees} by a simple algorithm:
Start with any minimum Steiner tree $S$ for $\STterms$.
If $\STangles{S} > 0$, apply the lemma to obtain $S'$.
By minimality of $S$, $\STangles{S'} < \STangles{S}$, and therefore, $\STangles{S'} \leq \STangles{S} - 1$.
Since $S$ is finite and $\STangles{S}$ is bounded by $6 \cdot |V_S|$, we obtain $\STangles{S'} = 0$ after at most $\STangles{S}$ repetitions.

To prove Lemma~\ref{lem:better_trees}, consider any Steiner tree $S$ with $\STangles{S} > 0$ and pick an arbitrary node $\STv \in V_S \setminus \STterms$ with an incident $60^\circ$ angle.
We examine the neighborhood of $\STv$ in $S$ and perform a case analysis based on the configuration of paths starting at $\STv$.
For every possible configuration, the analysis provides a transformation of the neighborhood of $\STv$ that is smaller or reduces the number of $60^\circ$ angles in $S$.
The considered neighborhood consists of a constant number of paths, each containing a constant number of nodes with degree greater than $2$.

\begin{figure}
    \centering
    \includegraphics{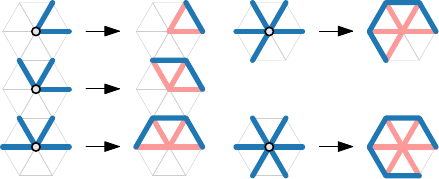}
    \caption{Consecutive edges around $\STv$ can be shortened. Red edges are removed, $\STv$ is marked.}
    \label{fig:consecutive_edges}
\end{figure}

\begin{figure}[t]
    \centering
    \makebox[\linewidth][c]{\includegraphics{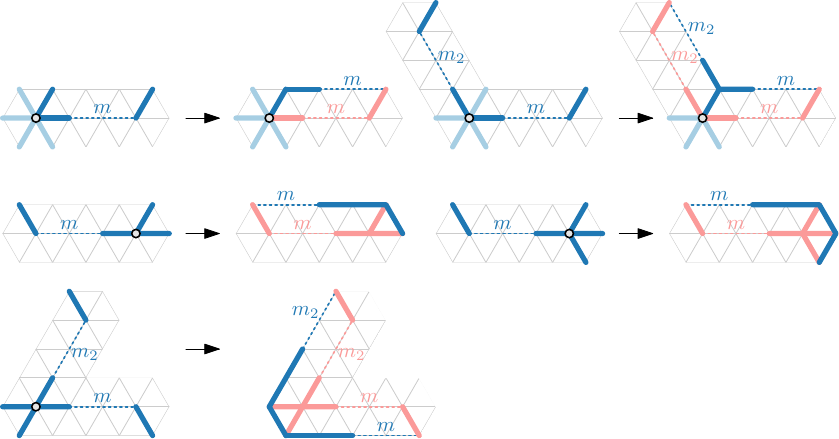}}
    \caption{Rearranging free paths can give a shorter tree. Light blue edges might also be present.}
    \label{fig:flip_patterns}
\end{figure}

Our case analysis is structured as follows:
First, we show how $S$ can be shortened if all edges incident to $\STv$ are consecutive; see Figure~\ref{fig:consecutive_edges}.
This already eliminates all cases where $\STv$ has degree $2$, $5$, or $6$.
Next, we classify configurations of paths where all internal nodes are non-terminals of degree $2$; we call them \emph{free} paths.
The edges on free paths can be rearranged arbitrarily without changing the size of $S$ or disconnecting $\STterms$.
If two such paths can be arranged to have a coinciding edge, or to reach the previous case, $S$ can be shortened;~see Figure~\ref{fig:flip_patterns}.
Excluding these situations reduces the number of remaining configurations significantly.
In the next step, we identify conditions for the first at most $3$ edges of the free paths at $\STv$ under which these edges can be replaced such that $\STangles{S}$ is reduced.
This leaves only configurations where these conditions are not satisfied.

The remaining cases are solved by a computer-aided search for transformations.
We define when a small subtree of a larger Steiner tree can be replaced with a Steiner tree of equal or less length, but with less $60^\circ$ angles.
We represent each possibility with a small graph around $\STv$.
We call these graphs \emph{partial Steiner trees}.
Any Steiner tree $S$ with $\STangles{S} > 0$ that eludes all previous cases must contain at least one of these partial trees as a subgraph.

\begin{figure}
    \centering
    \makebox[\linewidth][c]{
    \includegraphics{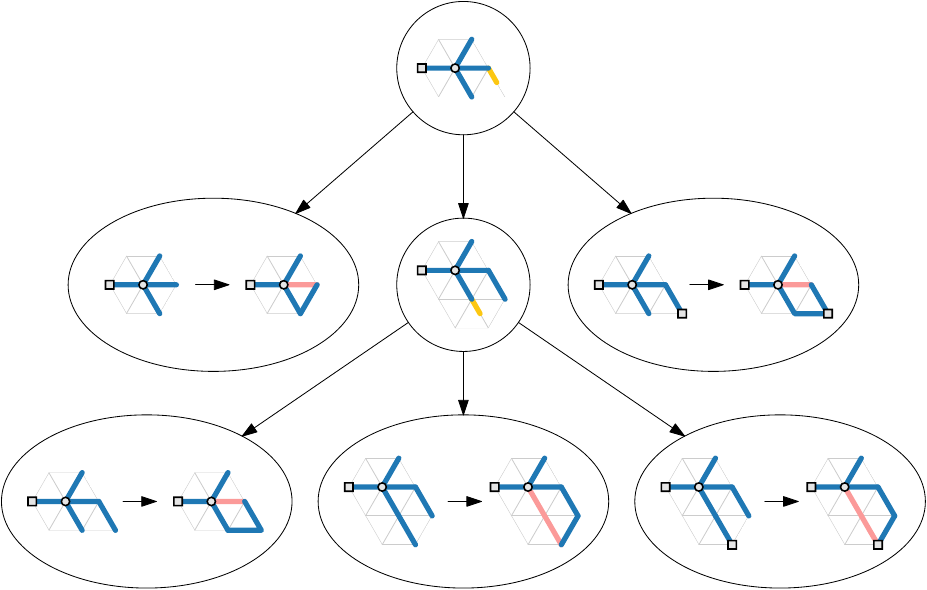}}
    \caption{Solution hierarchy for a partial Steiner tree.
    Square nodes are terminals, $\STv$ is marked with a circle. Two nodes are expanded. The remaining leaves all have an equivalent (or smaller) length tree with less $60^\circ$ angles at Steiner vertices.}
    \label{fig:hierarchy_example}
\end{figure}

For every partial Steiner tree, we generated a \emph{solution} defining a (size- or angle-reducing) transformation applicable to all Steiner trees containing that partial tree.
These solutions were generated using search algorithms based on the following principle:
The presence of some partial Steiner tree $R$ in a Steiner tree $S$ alone is sometimes not sufficient to provide a transformation for $S$.
To obtain more information, we choose a grid edge $e = \{v, w\} \in E$ with only one endpoint $v$ in $R$ and generate three new partial Steiner trees, $R_1$, $R_2$, and $R_3$.
In $R_1$, we mark $e$ as excluded, such that $S$ only contains $R_1$ if it does not contain $e$.
In $R_2$, we add $e$ and specify $w$ as a non-terminal.
$S$ only contains $R_2$ if it contains $e$ and does not have a terminal at $w$.
Finally, $R_3$ contains $e$ with a terminal at $w$.
Now, every Steiner tree $S$ that contains $R$ must contain at least one of the $R_i$, and each $R_i$ provides more information that can be used to find a suitable transformation.
The search algorithm applies this method recursively, constructing a ternary tree with the original partial tree as its root.
The recursion stops at a partial tree $R'$ when a transformation can be applied to $R'$ such that every Steiner tree $S$ containing $R'$ is reduced in its size or in $\STangles{S}$ by this transformation.
We call a ternary tree with this structure where every leaf is annotated with a transformation a \emph{solution hierarchy} for its root $R$, see Figure~\ref{fig:hierarchy_example}.
Our search algorithms found solution hierarchies for $192$ partial Steiner trees, solving all remaining configurations.\footnote{The source code and generated solutions are available at \url{https://anonymous.4open.science/r/steiner_tree_solver-FF45/}.}

\newpage

\bibliography{bibliography.bib}

\section*{AI statement} 
We used GenAI in three different ways while preparing this paper. 
We manually and humanly proved our main result in Section~\ref{sec:algorithm}.
The proof of Lemma~\ref{lem:nongrid-algo} was simplified using Claude Opus~5.5. 
The code that supports the proof in Section~\ref{sec:angle-theorem} was manually coded by a human co-author. 
We used Claude Opus 5.5 to check correctness and completeness of the implementation. 
Lastly, we used Gemini 4 Neon to proof-read the complete paper.

\appendix
\newpage

\section{No sharp turns}
\label{sec:app_angle_theorem}

Consider the grid Steiner tree problem in the triangular grid $G = (V, E)$ for a terminal set $\STterms \subset V$.
A grid Steiner tree $S = (V_S, E_S)$ on $P$ is a subgraph of $G$ that is a Steiner tree on $P$.
We call vertices in $V_S \setminus \STterms$ \emph{Steiner vertices} of $S$.
Let $\STpivots(S) = \STterms \cup \{v \in V_S \mid \STdeg_S(v) \geq 3\}$ be the set of terminals and Steiner vertices with degree at least $3$.
We call Steiner vertices with degree at least $3$ \emph{branch} nodes and the elements of $\STpivots(S)$ \emph{pivots}.
A path $\STpath$ in $S$ is called \emph{free} if it contains exactly two pivots, one at each endpoint.

In the triangular grid, two consecutive edges incident to the same node always form a $60^\circ$ angle.
Let $\STangles{S}$ denote the number of such angles between edges in $E_S$ occurring at Steiner vertices $v \in V_S \setminus \STterms$.

\angletheorem*

\bettertreeslemma*

The theorem follows from Lemma~\ref{lem:better_trees} by a simple algorithm:
Start with any minimum Steiner tree $S$ for $\STterms$.
If $\STangles{S} > 0$, apply the lemma to obtain $S'$.
By minimality of $S$, $\STangles{S'} < \STangles{S}$, and therefore, $\STangles{S'} \leq \STangles{S} - 1$.
Since $S$ is finite and $\STangles{S}$ is bounded by $6 \cdot |V_S|$, we obtain $\STangles{S'} = 0$ after at most $\STangles{S}$ repetitions.

The remainder of this section is dedicated to proving Lemma~\ref{lem:better_trees}.
Let $\STterms \subset V$ be a finite set of terminals and $S$ a finite Steiner tree for $\STterms$ with $\STangles{S} > 0$.
We will show how to transform $S$ into a Steiner tree $S'$ for $\STterms$ with $\STsize{S'} < \STsize{S}$ or $\STsize{S'} = \STsize{S}$ and $\STangles{S'} < \STangles{S}$.
To this end, we perform a case analysis over the presence of certain structures in $S$.
If $S$ contains such a structure, we provide a transformation exploiting it to solve $S$.
Otherwise, the absence of the structure reduces the remaining possibilities.

To start with, we cover some trivial size reductions.
If $S$ contains a non-terminal node $v$ with degree $1$, we can remove $v$ and its incident edge from $S$ to obtain a smaller Steiner tree $S'$ for $\STterms$.
If $S$ contains a free path $\STpath$ that is not a shortest path in the grid, we replace $\STpath$ with a shortest path between its endpoints.
The resulting connected graph has fewer edges than $S$ and connects all terminals.
If any transformation we present creates a cycle, we remove cycle edges (from the set of newly introduced edges) until the graph is cycle-free.
Since we never add more edges than we remove in one transformation, this always leads to a smaller Steiner tree.
We may now assume that $S$ is the union of edge-disjoint free paths, where each path is a shortest path in the grid.

In the following, we consider some Steiner vertex $\STv \in V_S \setminus \STterms$ with at least one $60^\circ$ angle formed by its incident edges in $S$.
The case analysis proceeds based on the configuration of edges and free paths incident to $\STv$.

\subsection{Consecutive incident edges}
\label{subsec:consecutive_edges}

If all edges incident to $\STv$ are consecutive, we remove $\STv$ and its incident edges, and add a path connecting all of $\STv$'s neighboring nodes in the order in which they appear as neighbors.
If $\STv$ has $m$ neighbors, we thereby remove $m$ edges and add only $m-1$ new edges, where $m \leq 6$.
See Fig.~\ref{fig:consecutive_edges}.
This already rules out cases where $\STv$ has degree $2$, $5$, or $6$.
$\STv$ is therefore a pivot, and each incident edge starts a free path with $\STv$ at one endpoint.

\subsection{Size reduction via path flips}
\label{subsec:turning_paths_shorten}

For any edge $e = \{\STv, w\}$ incident to $\STv$, let the direction pointing from $\STv$ to $w$ be the \emph{main direction} of the free path $\STpath(e)$ starting with $e$.
Since $\STpath(e)$ is a shortest path in the grid, its edges (when walking away from $\STv$) can use at most one other direction, which must be consecutive to the main direction.
If $\STpath(e)$ uses only edges in one direction, we call it a \emph{straight} path.
Otherwise, we call $\STpath(e)$ a \emph{turning} path and the other used direction its \emph{turning direction}.

A turning path $\STpath(e)$ of length $k$ and with main direction $d$ and turning direction $d'$ can be characterized by its sequence of edge directions $(d_1, \ldots, d_k) \in \{d, d'\}^k$, where $d_1 = d$ is the direction of $e$ and $d_i = d'$ for at least one $2 \leq i \leq k$.
Let $j$ be the smallest index with $d_j = d'$.
We define $\STpath'(e)$ as the path with direction sequence $(d_j, d_1, d_2, \ldots, d_{j-1}, d_{j+1}, \ldots, d_k)$.
$\STpath'(e)$ is a turning path from $\STv$ to the endpoint of $\STpath(e)$ (as is every permutation of $\STpath(e)$'s direction sequence).
It has main direction $d'$ and turning direction $d$.
Furthermore, the first $j$ edges of $\STpath(e)$ and $\STpath'(e)$ lead to the same grid node, and the edges $j+1, \ldots, k$ of both paths are identical.
We call the transformation of $S$ that replaces $\STpath(e)$ with $\STpath'(e)$ a \emph{flip}.
A flip does not change the size or connectivity of $S$.
Locally, flipping $\STpath(e)$ replaces $e$ with an edge $e' = \{\STv, w'\}$, where $w'$ is the neighbor of $\STv$ in direction $d'$.

We utilize path flips as follows.
If there are two edges $e_1, e_2$ incident to $\STv$ such that flipping $\STpath(e_1)$, $\STpath(e_2)$, or both, creates coinciding edges, we perform the flips and remove those edges, reducing the size of $S$.
For example, if $e_1$ and $e_2$ are consecutive, and $\STpath(e_1)$ can be flipped such that its new first edge coincides with $e_2$, at least this edge can be removed.
If any combination of flips performed on the free paths incident to $\STv$ arranges the new incident edges of $\STv$ consecutively, we perform the flips and apply the transformation described in Section~\ref{subsec:consecutive_edges}.
The configurations displayed in Fig.~\ref{fig:flip_patterns} cover all situations where our path flipping rules are applicable at $\STv$.

\subsection{Angle elimination patterns}
\label{subsec:conditional_solutions}

In this section, we consider the subgraph of $S$ that consists of $\STv$ and the first up to $3$ edges of all free paths incident to $\STv$.
We present conditions under which this subgraph can be replaced such that $\STangles{S}$ is reduced while maintaining the size and connectivity of $S$.
For this, we introduce the following notation:
Let $\STpath$ be a free path starting at $\STv$.
Then $\STplen{\STpath}$ denotes the \emph{length}, i.e., the number of edges of $\STpath$.
Let $\STstraight{\STpath}$ (resp.\ $\STturns{\STpath}$) be a predicate that is true if and only if $\STplen{\STpath} \geq 2$ and the first two edges of $\STpath$ have the same direction (resp.\ not the same direction).
We say that $\STpath$'s second edge is \emph{straight} if $\STstraight{\STpath}$ is true, and it \emph{turns} if $\STturns{\STpath}$ is true.

In the following, we formulate conditions for the paths incident to $\STv$ and describe the corresponding transformations.
Afterward, we will categorize the remaining configurations, for which none of these conditions hold, into groups of \emph{case prototypes}.
These groups are later handled by computer-generated solutions.
Section~\ref{subsec:hierarchical_solutions} describes how the solutions for case prototypes are structured.
The purpose of the conditional transformations described here is to reduce the number of case prototypes significantly.
Many configurations appear to require individual solutions, which is the reason why we chose to generate them with a computer instead of constructing them manually.

\subsubsection{Conditions for degree 3}
\label{subsubsec:deg3_conditions}

\begin{figure}
    \centering
    \includegraphics{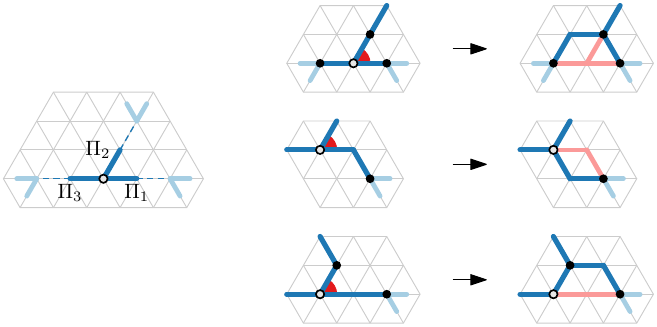}
    \caption{(Left) The only remaining pattern of $3$ edges incident to $\STv$.
    Each incident edge starts a free path that may be straight or turn in the direction of a light blue edge.
    If any free path turns in a direction without a light blue edge, a path flip can shorten the tree.
    (Right) The conditional transformations reducing the number of $60^\circ$ angles (Equations \ref{eqn:condition_d3_1}--\ref{eqn:condition_d3_3} top to bottom).
    Black circles mark the nodes where the incident edges change.}
    \label{fig:case_3_degree_3}
\end{figure}

Recall that we may assume that $\STv$ has degree $3$ or $4$, and that no path flip operations at $\STv$ can shorten $S$ now.
If $\STv$ has degree $3$, there is only one configuration of its incident edges that contains a $60^\circ$ angle and is not consecutive, up to rotation and reflection; see Fig.~\ref{fig:case_3_degree_3} (left).
Without loss of generality, say the three edges extend from $\STv$ into the right, up-right, and left directions.
We label the edges $e_1$, $e_2$, and $e_3$ in this order, and call their respective free paths $\STpath_1$, $\STpath_2$, and $\STpath_3$.
For each path, one potential turning direction enables a path flip operation, so each path is only allowed to turn in one direction.

\subparagraph*{Conditional transformations.}

The first condition that is sufficient to reduce the number of $60^\circ$ angles in $S$ is
\begin{equation}
    \STplen{\STpath_1} \geq 2 \wedge \STstraight{\STpath_2} \wedge \STplen{\STpath_3} \geq 2.
    \label{eqn:condition_d3_1}
\end{equation}
If this condition holds, we can remove the first edge of each path, along with $\STv$ and its incident $60^\circ$ angle, and place $3$ new edges without introducing any new angles.
See Fig.~\ref{fig:case_3_degree_3} (right).
Note that the transformation works regardless of which way the paths $\STpath_1$ and $\STpath_3$ continue after their first edge.
We only require that they \emph{do} continue for at least one more edge.
The second condition for the case with degree $3$ is
\begin{equation}
    \STplen{\STpath_1} \geq 3 \wedge \STturns{\STpath_1}.
    \label{eqn:condition_d3_2}
\end{equation}
If the second edge of $\STpath_1$ turns and $\STpath_1$ has at least one more edge, we can flip $\STpath_1$, leaving $\STv$ with only $120^\circ$ angles.
This works for any configuration of $\STpath_2$ and $\STpath_3$.
Finally, the third condition is
\begin{equation}
    \STplen{\STpath_1} \geq 3 \wedge \STstraight{\STpath_1} \wedge \STturns{\STpath_2}.
    \label{eqn:condition_d3_3}
\end{equation}
If the second edge of $\STpath_1$ is straight, we remove its first two edges and connect the path to the corner of $\STpath_2$ instead of $\STv$, eliminating the angle.
No new angles can be created if $\STplen{\STpath_1} \geq 3$.

\subparagraph*{Categorization of the remaining cases.}

It remains to solve configurations that do not satisfy the conditions defined above.
We will categorize these configurations into groups of \emph{case prototypes}, where each prototype represents a subset of all possible configurations.
We have to show that every possible configuration of the first (up to) $3$ edges of $\STpath_1$, $\STpath_2$, and $\STpath_3$ either satisfies one of the conditions \ref{eqn:condition_d3_1}--\ref{eqn:condition_d3_3} or is represented by a case prototype.

First, we describe how we characterize the set of all configurations.
Each configuration is a combination of the paths incident to $\STv$.
For each path $\STpath_i$, we examine the length $\STplen{\STpath_i}$ and the direction of its second edge, if it exists.
It is sufficient to consider the following $5$ disjoint cases:
\begin{itemize}
    \item $\STplen{\STpath_i} = 1$ (length exactly $1$)
    \item $\STplen{\STpath_i} = 2 \wedge \STstraight{\STpath_i}$ (length exactly $2$ and straight second edge)
    \item $\STplen{\STpath_i} \geq 3 \wedge \STstraight{\STpath_i}$ (length at least $3$ and straight second edge)
    \item $\STplen{\STpath_i} = 2 \wedge \STturns{\STpath_i}$ (length exactly $2$ and turning second edge)
    \item $\STplen{\STpath_i} \geq 3 \wedge \STturns{\STpath_i}$ (length at least $3$ and turning second edge)
\end{itemize}
Using this set of cases, the set of all configurations for $\STv$ with degree $3$ contains $5^3 = 125$ combinations.
We now count how many of these are already covered by the conditional transformations.
Condition~\ref{eqn:condition_d3_1} requires all paths to have length at least $2$, i.e., $\STplen{\STpath_i} \neq 1$.
This includes $4$ cases for each path.
It additionally requires the second edge of $\STpath_2$ to be straight, excluding $2$ cases for $\STpath_2$.
Therefore, condition~\ref{eqn:condition_d3_1} covers $4 \cdot 2 \cdot 4 = 32$ configurations.
Condition~\ref{eqn:condition_d3_2} covers only one case for $\STpath_1$, but all cases for the other paths, amounting to $1 \cdot 5 \cdot 5 = 25$ configurations.
We need to account for the overlap of the two conditions.
It holds that $(\ref{eqn:condition_d3_1}) \wedge (\ref{eqn:condition_d3_2}) \iff \STplen{\STpath_1} \geq 3 \wedge \STturns{\STpath_1} \wedge \STstraight{\STpath_2} \wedge \STplen{\STpath_3} \geq 2$.
Both conditions are satisfied by $1 \cdot 2 \cdot 4 = 8$ configurations.
Condition~\ref{eqn:condition_d3_3} covers $1 \cdot 2 \cdot 5 = 10$ configurations.
Due to $\STstraight{\STpath_1}$ and $\STturns{\STpath_2}$, it has no overlap with the other conditions.
The total number of configurations satisfying our conditions is thus $32 + 25 - 8 + 10 = 59$.
This leaves $125 - 59 = 66$ configurations to be solved.

\begin{figure}
    \centering
    \includegraphics{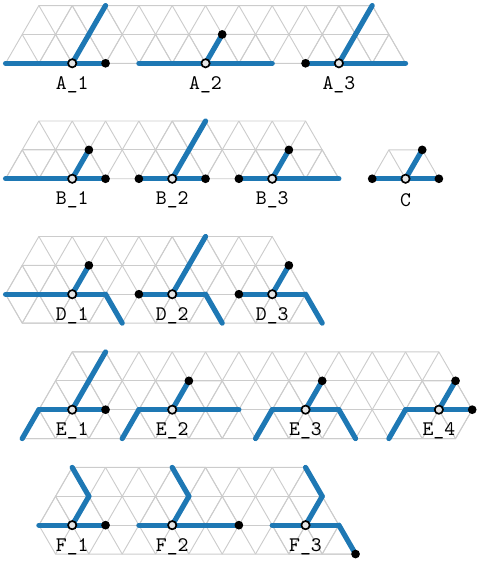}
    \caption{Prototype subgraphs for degree $3$ of $\STv$.
    Black circles indicate the pivots where the paths must end.
    The blue edges are required.
    Paths that do not end with a black circle may either continue arbitrarily or end after the required edges.}
    \label{fig:case_groups_deg_3}
\end{figure}

Next, we present the groups of case prototypes.
Each group is identified by a capital letter \STgroup{A}, \STgroup{B}, \ldots, and the prototypes in a group are numbered.
A case prototype represents one or more combinations of the five cases for each path.
For example, prototype \STgroup{A\_1} represents $\STplen{\STpath_1} = 1 \wedge \STstraight{\STpath_2} \wedge \STstraight{\STpath_3}$.
It therefore covers $1 \cdot 2 \cdot 2 = 4$ configurations.
Table~\ref{tab:case_groups_deg_3} shows all prototypes for the configurations where $\STv$ has degree $3$.
Fig.~\ref{fig:case_groups_deg_3} illustrates the corresponding subgraphs of $S$.

\begin{table}
    \centering
    \begin{tabular}{lcccc}
        Prototype & $\STpath_1$ & $\STpath_2$ & $\STpath_3$ & \# Configurations\\
        \hline
        \STgroup{A\_1}      & $= 1$ & $\STs$ & $\STs$  & $4$\\
        \STgroup{A\_2}      & $\STs$ & $= 1$ & $\STs$  & $4$\\
        \STgroup{A\_3}      & $\STs$ & $\STs$ & $= 1$  & $4$\\
        \hline
        \STgroup{B\_1}      & $= 1$ & $=1$ & $\STs$  & $2$\\
        \STgroup{B\_2}      & $= 1$ & $\STs$ & $= 1$  & $2$\\
        \STgroup{B\_3}      & $\STs$ & $= 1$ & $= 1$  & $2$\\
        \hline
        \STgroup{C}         & $= 1$ & $= 1$ & $= 1$  & $1$\\
        \hline
        \STgroup{D\_1}      & $\STt$ & $= 1$ & $\STs$  & $4$\\
        \STgroup{D\_2}      & $\STt$ & $\STs$ & $= 1$  & $4$\\
        \STgroup{D\_3}      & $\STt$ & $= 1$ & $= 1$  & $2$\\
        \hline
        \STgroup{E\_1}      & $= 1$ & $\STs$ & $\STt$  & $4$\\
        \STgroup{E\_2}      & $\STs$ & $= 1$ & $\STt$  & $4$\\
        \STgroup{E\_3}      & $\STt$ & $= 1$ & $\STt$  & $4$\\
        \STgroup{E\_4}      & $= 1$ & $= 1$ & $\STt$  & $2$\\
        \hline
        \STgroup{F\_1}      & $= 1$ & $\STt$ & & $10$\\
        \STgroup{F\_2}      & $= 2 \wedge \STs$ & $\STt$ & & $10$\\
        \STgroup{F\_3}      & $= 2 \wedge \STt$ & $\STt$ & & $10$
    \end{tabular}
    \caption{Case prototype definitions for degree $3$ of $\STv$.
    Entries ``$=k$'' in column $\STpath_i$ represent the condition $\STplen{\STpath_i} = k$.
    Empty cells in column $\STpath_i$ mean that the prototype has no condition for path $\STpath_i$.
    The number of covered configurations per row is the product of the numbers of cases in the three middle columns.
    Entries $\STs$ and $\STt$ count as $2$, entries ``$=1$'' and ``$=2 \wedge \STs/\STt$'' count as $1$, and empty cells count as $5$.}
    \label{tab:case_groups_deg_3}
\end{table}

Summing up the numbers of configurations covered by all prototypes in groups \STgroup{A}--\STgroup{F} gives $73$.
We have to show that not too many prototypes have overlapping configurations with each other and with the conditions discussed above.
First, observe that there is no overlap between any two case groups.
Each group has a defining feature that sets it apart from all other groups:
In groups \STgroup{D}, \STgroup{E}, and \STgroup{F}, $\STturns{\STpath_1}$, $\STturns{\STpath_3}$, and $\STturns{\STpath_2}$ holds, respectively.
In group \STgroup{C}, all paths have length $1$.
In group \STgroup{A}, exactly one path has length $1$.
In group \STgroup{B}, exactly two paths have length $1$.
Now, observe that there is no overlap within each group either.
Each pair of rows in Table~\ref{tab:case_groups_deg_3} has mutually exclusive conditions in at least one column.
Thus, the groups contain $73$ distinct configurations.

Next, consider the conditions \ref{eqn:condition_d3_1}--\ref{eqn:condition_d3_3} again.
Condition~\ref{eqn:condition_d3_1} requires all paths to have length at least $2$, which is only satisfied by \STgroup{F\_2} and \STgroup{F\_3}.
These prototypes do not satisfy $\STstraight{\STpath_2}$.
Condition~\ref{eqn:condition_d3_3} requires $\STpath_2$ to turn at its second edge, which is only satisfied in group \STgroup{F}.
Here, $\STplen{\STpath_1} \geq 3$ is not satisfied.
Finally, condition~\ref{eqn:condition_d3_2} requires $\STpath_1$ to turn at its second edge and have length at least $3$, which is only satisfied in group \STgroup{D} and prototype \STgroup{E\_3}.
Since condition~\ref{eqn:condition_d3_2} includes only one case for $\STpath_1$, we need to count how many cases for the other paths these prototypes contain to calculate the overlap.
For \STgroup{D\_1}, \STgroup{D\_2}, \STgroup{D\_3}, and \STgroup{E\_3}, we obtain $2$, $2$, $1$, and $2$ overlapping configurations, respectively.
Therefore, we conclude that the groups \STgroup{A}--\STgroup{F} cover $73 - 7 = 66$ configurations violating the previous conditions, i.e., all remaining configurations.

Next, if $\STv$ has degree $4$, there are two possible arrangements of its incident edges that are not consecutive (up to rotation and reflection).
We refer to them as \emph{X} and \emph{trident} cases.

\subsubsection{Conditions for degree 4: X case}
\label{subsubsec:deg4_X_conditions}

\begin{figure}
    \centering
    \includegraphics{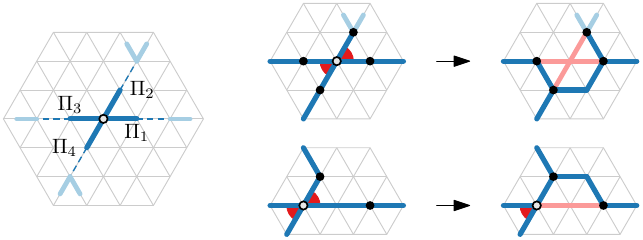}
    \caption{(Left) The possible turning directions of the four paths incident to $\STv$ in the X case.
    Due to symmetries, we assume that $\STpath_1$ and $\STpath_3$ never turn.
    (Right) The conditional transformations reducing the number of $60^\circ$ angles (Equations~\ref{eqn:condition_d4X_1} (top) and \ref{eqn:condition_d4X_2} (bottom)).}
    \label{fig:case_3_deg_4_X}
\end{figure}

Without loss of generality, let the four edges $e_1, \ldots, e_4$ incident to $\STv$ extend in the right, up-right, left, and down-left directions, respectively.
Let $\STpath_1, \ldots, \STpath_4$ be their respective free paths.
Observe that only $\STpath_2$ and $\STpath_4$ or $\STpath_1$ and $\STpath_3$ may be turning paths simultaneously.
Otherwise, if any other combination of paths was turning, a path flip operation from Section~\ref{subsec:turning_paths_shorten} would be applicable.
We assume without loss of generality that $\STpath_1$ and $\STpath_3$ are never the turning paths.
See Fig.~\ref{fig:case_3_deg_4_X} (left).

\subparagraph*{Conditional transformations.}

The following conditions are sufficient for transformations:
\begin{align}
    &\STplen{\STpath_1} \geq 2 \wedge \STplen{\STpath_2} \geq 2 \wedge \STplen{\STpath_3} \geq 2 \wedge \STstraight{\STpath_4}\label{eqn:condition_d4X_1}\\
    &\STplen{\STpath_1} \geq 3 \wedge \STturns{\STpath_2}\label{eqn:condition_d4X_2}
\end{align}
If condition~\ref{eqn:condition_d4X_1} holds, we remove the first edge of each path, along with $\STv$, and connect the paths with $4$ new edges forming a path that creates no $60^\circ$ angles.
If condition~\ref{eqn:condition_d4X_2} holds, we replace the first two edges of $\STpath_1$ with edges connecting to the corner of $\STpath_2$.
This removes one of the two $60^\circ$ angles.
See Fig.~\ref{fig:case_3_deg_4_X} (right).
Both transformations can also be applied when they are rotated by $180^\circ$ around $\STv$.

\subparagraph*{Categorization of the remaining cases.}

We categorize the remaining cases into groups \STgroup{G}--\STgroup{I} and show that this is sufficient as before.
Due to symmetries, the analysis is less straightforward in this case.
We first define the set of configurations to consider:
For paths $\STpath_1$ and $\STpath_3$, we only have $3$ options now, identified by length $1$, length $2$, and length $\geq 3$.
For paths $\STpath_2$ and $\STpath_4$, it is sufficient to consider the $3$ options $\STplen{\STpath_i} = 1$, $\STstraight{\STpath_i}$, and $\STturns{\STpath_i}$.
Counting all configurations based on this gives $3^4 = 81$.
Observe that this set of configurations contains pairs which are rotation-symmetric to each other; the only configurations without a rotated partner are rotation-symmetric to themselves.
For such pairs, it is sufficient to cover one of the two versions with a conditional transformation or a case prototype.
We account for this when calculating the sets of covered configurations.

Condition~\ref{eqn:condition_d4X_1}, as stated above, covers $2 \cdot 2 \cdot 2 \cdot 1 = 8$ configurations.
Of these, only the ones where $\STpath_2$ turns have rotations that were not already counted, so we obtain $2 \cdot 1 \cdot 2 \cdot 1 = 4$ additional configurations by rotation.
In total, condition~\ref{eqn:condition_d4X_1} covers $8 + 4 = 12$ configurations.
Similarly, condition~\ref{eqn:condition_d4X_2} covers $1 \cdot 1 \cdot 3 \cdot 3 = 9$ configurations without rotation.
Of the $9$ rotated configurations, only one was already counted (the one with $\STplen{\STpath_3} \geq 3 \wedge \STturns{\STpath_4}$).
Thus, condition~\ref{eqn:condition_d4X_2} covers $9 + 8 = 17$ configurations.

The combined condition $(\ref{eqn:condition_d4X_1}) \wedge (\ref{eqn:condition_d4X_2}) \iff \STplen{\STpath_1} \geq 3 \wedge \STturns{\STpath_2} \wedge \STplen{\STpath_3} \geq 2 \wedge \STstraight{\STpath_4}$ is satisfied by $1 \cdot 1 \cdot 2 \cdot 1 = 2$ configurations.
They are both asymmetric, so $4$ configurations satisfy both conditions when accounting for rotations.
Since condition~\ref{eqn:condition_d4X_1} and the rotated condition~\ref{eqn:condition_d4X_2} ($\STplen{\STpath_3} \geq 3 \wedge \STturns{\STpath_4}$) cannot be satisfied simultaneously, no other overlap occurs, and the two conditions cover $12 + 17 - 4 = 25$ configurations.

\begin{figure}
    \centering
    \includegraphics{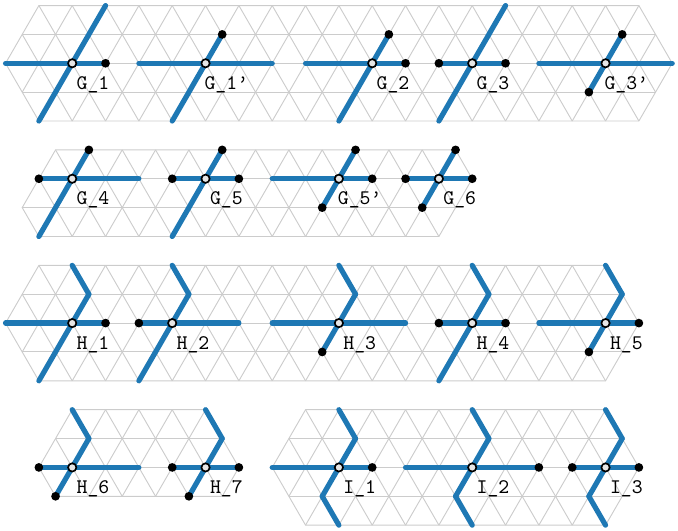}
    \caption{Prototype subgraphs for degree $4$ of $\STv$ in the X case.}
    \label{fig:case_groups_deg_4_X}
\end{figure}

Table~\ref{tab:case_groups_deg_4_X} shows the prototype definitions and Fig.~\ref{fig:case_groups_deg_4_X} illustrates the corresponding subgraphs.
For prototypes \STgroup{G\_1}, \STgroup{G\_3}, and \STgroup{G\_5}, we include reflected versions \STgroup{G\_i'}.
In Section~\ref{subsec:hierarchical_solutions}, we will show that these prototypes do not need to be solved separately.
The total number of configurations covered by the groups \STgroup{G}--\STgroup{I} is $68$.
There is no overlap between the groups due to the turning path conditions.
Within each group, there is also no overlap, even when accounting for rotations.

Condition~\ref{eqn:condition_d4X_1} requires all paths to have length at least $2$, leaving only prototype \STgroup{I\_2} for potential overlap.
But since \STgroup{I\_2} requires both paths to turn, no configurations covered by the prototypes satisfy condition~\ref{eqn:condition_d4X_1}.
Condition~\ref{eqn:condition_d4X_2} requires at least one path to turn, ruling out group \STgroup{G}.
The path starting in the consecutive direction to the turning path must have length at least $3$.
This leads to the following overlaps:
\begin{itemize}
    \item \STgroup{H\_2}: $\STplen{\STpath_1} \geq 3 \wedge \STturns{\STpath_2} \wedge \STplen{\STpath_3} = 1 \wedge \STstraight{\STpath_4} \implies 1$
    \item \STgroup{H\_3}: $\STplen{\STpath_1} \geq 3 \wedge \STturns{\STpath_2} \wedge \STplen{\STpath_3} \geq 2 \wedge \STplen{\STpath_4} = 1 \implies 2$ ($2$ options for $\STpath_3$)
    \item \STgroup{H\_6}: $\STplen{\STpath_1} \geq 3 \wedge \STturns{\STpath_2} \wedge \STplen{\STpath_3} = 1 \wedge \STplen{\STpath_4} = 1 \implies 1$
    \item \STgroup{I\_1}: $\STplen{\STpath_1} = 1 \wedge \STturns{\STpath_2} \wedge \STplen{\STpath_3} \geq 3 \wedge \STturns{\STpath_4} \implies 1$ (condition rotated)
    \item \STgroup{I\_2}: $\STplen{\STpath_1} = 2 \wedge \STturns{\STpath_2} \wedge \STplen{\STpath_3} \geq 3 \wedge \STturns{\STpath_4} \implies 1$ (condition rotated)
\end{itemize}
Note that every overlapping configuration is asymmetric, so we have to account for rotated versions in all cases.
In total, condition~\ref{eqn:condition_d4X_2} is satisfied by $2 \cdot 6 = 12$ configurations that are also covered by groups \STgroup{G}--\STgroup{I}.

Combining the counts, we have $25 + 68 - 12 = 81$ covered configurations, showing that, in the X case, all possible arrangements of the first (up to) $3$ edges of $\STpath_1, \ldots, \STpath_4$ are covered.

\begin{table}
    \centering
    \begin{tabular}{lccccc}
        Prototype & $\STpath_1$ & $\STpath_2$ & $\STpath_3$ & $\STpath_4$ & \# Configurations\\
        \hline
        \STgroup{G\_1}     & $= 1$ & $\STs$ & $\geq 2$ & $\STs$ & $2 \cdot 2 = 4$\\
        \STgroup{G\_1'}      & $\geq 2$ & $= 1$ & $\geq 2$ & $\STs$ & $2 \cdot 4 = 8$\\
        \STgroup{G\_2}      & $= 1$ & $= 1$ & $\geq 2$ & $\STs$ & $2 \cdot 2 = 4$\\
        \STgroup{G\_3}      & $= 1$ & $\STs$ & $= 1$ & $\STs$ & $1 \cdot 1 = 1$\\
        \STgroup{G\_3'}     & $\geq 2$ & $= 1$ & $\geq 2$ & $= 1$ & $1 \cdot 4 = 4$\\
        \STgroup{G\_4}      & $\geq 2$ & $= 1$ & $= 1$ & $\STs$ & $2 \cdot 2 = 4$\\
        \STgroup{G\_5}      & $= 1$ & $= 1$ & $= 1$ & $\STs$ & $2 \cdot 1 = 2$\\
        \STgroup{G\_5'}     & $= 1$ & $= 1$ & $\geq 2$ & $= 1$ & $2 \cdot 2 = 4$\\
        \STgroup{G\_6}      & $= 1$ & $= 1$ & $= 1$ & $= 1$ & $1 \cdot 1 = 1$\\
        \hline
        \STgroup{H\_1}      & $= 1$ & $\STt$ & $\geq 2$ & $\STs$ & $2 \cdot 2 = 4$\\
        \STgroup{H\_2}      & $\geq 2$ & $\STt$ & $= 1$ & $\STs$ & $2 \cdot 2 = 4$\\
        \STgroup{H\_3}      & $\geq 2$ & $\STt$ & $\geq 2$ & $= 1$ & $2 \cdot 4 = 8$\\
        \STgroup{H\_4}      & $= 1$ & $\STt$ & $= 1$ & $\STs$ & $2 \cdot 1 = 2$\\
        \STgroup{H\_5}      & $= 1$ & $\STt$ & $\geq 2$ & $= 1$ & $2 \cdot 2 = 4$\\
        \STgroup{H\_6}      & $\geq 2$ & $\STt$ & $= 1$ & $= 1$ & $2 \cdot 2 = 4$\\
        \STgroup{H\_7}      & $= 1$ & $\STt$ & $= 1$ & $= 1$ & $2 \cdot 1 = 2$\\
        \hline
        \STgroup{I\_1}      & $= 1$ & $\STt$ & $\geq 2$ & $\STt$ & $2 \cdot 2 = 4$\\
        \STgroup{I\_2}      & $= 2$ & $\STt$ & $\geq 2$ & $\STt$ & $2 \cdot 2 - 1 = 3$\\
        \STgroup{I\_3}      & $= 1$ & $\STt$ & $= 1$ & $\STt$ & $1 \cdot 1 = 1$
    \end{tabular}
    \caption{Case prototype definitions for degree $4$ of $\STv$ in the X case.
    For asymmetric prototypes, we multiply the number of covered configurations by $2$ to account for the rotated variants.
    The only prototype where this leads to overcounting is \STgroup{I\_2}, where we subtract the additional symmetric case.}
    \label{tab:case_groups_deg_4_X}
\end{table}

\subsubsection{Conditions for degree 4: Trident case}
\label{subsubsec:deg4_trident_conditions}

\begin{figure}
    \centering
    \includegraphics{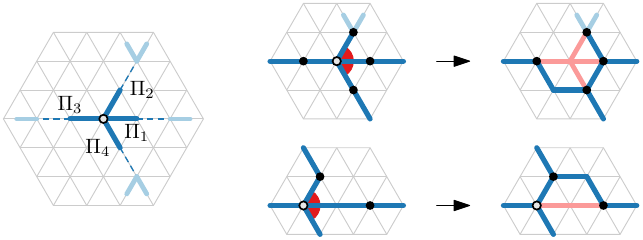}
    \caption{(Left) The possible turning directions of the four paths incident to $\STv$ in the trident case.
    Due to the path flip operations, we can assume that $\STpath_1$ and $\STpath_3$ never turn.
    (Right) The conditional transformations reducing the number of $60^\circ$ angles (Equations~\ref{eqn:condition_d4trident_1} (top) and \ref{eqn:condition_d4trident_2} (bottom)).}
    \label{fig:case_3_deg_4_trident}
\end{figure}

In the trident case, without loss of generality, let the four edges $e_1, \ldots, e_4$ incident to $\STv$ extend in the right, up-right, left, and down-right directions, respectively.
Let $\STpath_1, \ldots, \STpath_4$ be their respective free paths.
Observe that $\STpath_1$ and $\STpath_3$ are not allowed to turn, and $\STpath_2$ and $\STpath_4$ must not turn toward the right.
See Fig.~\ref{fig:case_3_deg_4_trident} (left).

\subparagraph*{Conditional transformations.}

In the trident case, we can use the same conditions for path transformations as in the X case:
\begin{align}
    &\STplen{\STpath_1} \geq 2 \wedge \STplen{\STpath_2} \geq 2 \wedge \STplen{\STpath_3} \geq 2 \wedge \STstraight{\STpath_4} \label{eqn:condition_d4trident_1}\\
    &\STplen{\STpath_1} \geq 3 \wedge \STturns{\STpath_2}\label{eqn:condition_d4trident_2}
\end{align}
Note that $\STpath_4$ now refers to a different path than before.
The transformations corresponding to conditions~\ref{eqn:condition_d4trident_1} and \ref{eqn:condition_d4trident_2} are similar to the X case (see Fig.~\ref{fig:case_3_deg_4_trident} (right)).
In this case, the configurations can be symmetric by reflection over the $x$-axis.

\subparagraph*{Categorization of the remaining cases.}

We characterize the set of possible configurations by the following options:
Paths $\STpath_1$ and $\STpath_3$ can have length $1$, length $2$, and length $\geq 3$.
Paths $\STpath_2$ and $\STpath_4$ have the options $\STplen{\STpath_i} = 1$, $\STstraight{\STpath_i}$, and $\STturns{\STpath_i}$.
We obtain a set of $3^4 = 81$ configurations.
Those configurations which are not reflection-symmetric to themselves have a symmetric partner in the set.

Condition~\ref{eqn:condition_d4trident_1} is satisfied by $2 \cdot 2 \cdot 2 \cdot 1 = 8$ configurations.
The ones where $\STpath_2$ turns are not symmetric, adding $2 \cdot 1 \cdot 2 \cdot 1 = 4$ configurations to the count.
Thus, $8 + 4 = 12$ configurations satisfy condition~\ref{eqn:condition_d4trident_1} when accounting for symmetry.
Condition~\ref{eqn:condition_d4trident_2} is satisfied by $1 \cdot 1 \cdot 3 \cdot 3 = 9$ configurations.
The ones where $\STpath_4$ does not turn are not symmetric, adding $1 \cdot 1 \cdot 3 \cdot 2 = 6$ configurations.
Therefore, $9 + 6 = 15$ configurations satisfy condition~\ref{eqn:condition_d4trident_2}.

The combined condition $(\ref{eqn:condition_d4trident_1}) \wedge (\ref{eqn:condition_d4trident_2}) \iff \STplen{\STpath_1} \geq 3 \wedge \STturns{\STpath_2} \wedge \STplen{\STpath_3} \geq 2 \wedge \STstraight{\STpath_4}$ is satisfied by $1 \cdot 1 \cdot 2 \cdot 1 = 2$ configurations.
They are both asymmetric, so $4$ configurations satisfy both conditions when accounting for reflection.
Since condition~\ref{eqn:condition_d4trident_1} and the reflected condition~\ref{eqn:condition_d4trident_2} ($\STplen{\STpath_1} \geq 3 \wedge \STturns{\STpath_4}$) cannot be satisfied simultaneously, no other overlap occurs, and the two conditions cover $12 + 15 - 4 = 23$ configurations.

\begin{figure}
    \centering
    \includegraphics{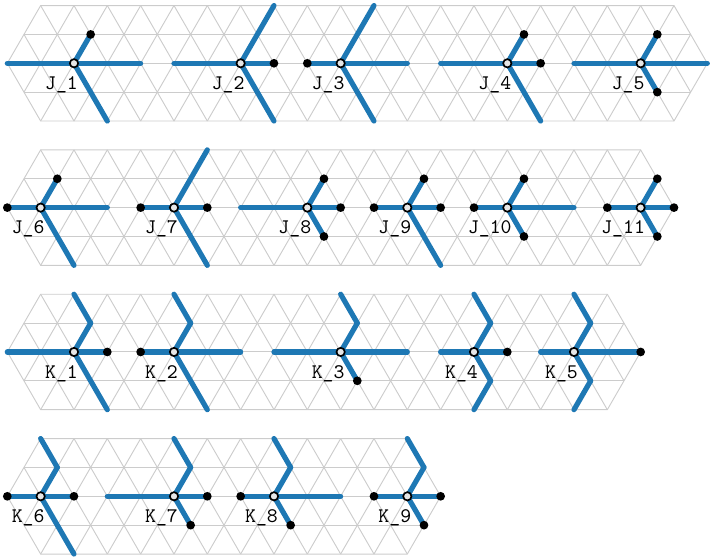}
    \caption{Prototype subgraphs for degree $4$ of $\STv$ in the trident case.}
    \label{fig:case_groups_deg_4_trident}
\end{figure}

Table~\ref{tab:case_groups_deg_4_trident} shows the prototype definitions and Fig.~\ref{fig:case_groups_deg_4_trident} illustrates the corresponding subgraphs.
The total number of configurations covered by the groups \STgroup{J} and \STgroup{K} is $66$.
There is no overlap between the groups due to the turning condition on $\STpath_2$.
Within each group, there is also no overlap, even when accounting for reflection; consider the exact path length conditions to see this.

Condition~\ref{eqn:condition_d4trident_1} requires all paths to have length at least $2$, leaving only prototype \STgroup{K\_5} for potential overlap.
Since \STgroup{K\_5} requires both paths to turn, no configurations satisfying condition~\ref{eqn:condition_d4trident_1} are covered by the prototypes.
Condition~\ref{eqn:condition_d4trident_2} requires at least one path to turn, ruling out group \STgroup{J}.
Since it requires $\STpath_1$ to have length at least $3$, only \STgroup{K\_2}, \STgroup{K\_3}, and \STgroup{K\_8} remain.
The overlaps are as follows:
\begin{itemize}
    \item \STgroup{K\_2}: $\STplen{\STpath_1} \geq 3 \wedge \STturns{\STpath_2} \wedge \STplen{\STpath_3} = 1 \wedge \STstraight{\STpath_4} \implies 1$
    \item \STgroup{K\_3}: $\STplen{\STpath_1} \geq 3 \wedge \STturns{\STpath_2} \wedge \STplen{\STpath_3} \geq 2 \wedge \STplen{\STpath_4} = 1 \implies 2$ ($2$ options for $\STpath_3$)
    \item \STgroup{K\_8}: $\STplen{\STpath_1} \geq 3 \wedge \STturns{\STpath_2} \wedge \STplen{\STpath_3} = 1 \wedge \STplen{\STpath_4} = 1 \implies 1$
\end{itemize}
Since every overlapping configuration is asymmetric, we have to account for reflections.
We obtain $2 \cdot 4 = 8$ configurations satisfying condition~\ref{eqn:condition_d4trident_2} that are covered by groups \STgroup{J} and \STgroup{K}.

Combining the counts, we have $23 + 66 - 8 = 81$ covered configurations, showing that all possible arrangements of the first (up to) $3$ edges of $\STpath_1, \ldots, \STpath_4$ are also covered in the trident case.

\begin{table}
    \centering
    \begin{tabular}{lccccc}
        Prototype & $\STpath_1$ & $\STpath_2$ & $\STpath_3$ & $\STpath_4$ & \# Configurations\\
        \hline
        \STgroup{J\_1}     & $\geq 2$ & $= 1$ & $\geq 2$ & $\STs$ & $2 \cdot 4 = 8$\\
        \STgroup{J\_2}     & $= 1$ & $\STs$ & $\geq 2$ & $\STs$ & $1 \cdot 2 = 2$\\
        \STgroup{J\_3}     & $\geq 2$ & $\STs$ & $= 1$ & $\STs$ & $1 \cdot 2 = 2$\\
        \STgroup{J\_4}     & $= 1$ & $= 1$ & $\geq 2$ & $\STs$ & $2 \cdot 2 = 4$\\
        \STgroup{J\_5}     & $\geq 2$ & $= 1$ & $\geq 2$ & $= 1$ & $1 \cdot 4 = 4$\\
        \STgroup{J\_6}     & $\geq 2$ & $= 1$ & $= 1$ & $\STs$ & $2 \cdot 2 = 4$\\
        \STgroup{J\_7}     & $= 1$ & $\STs$ & $= 1$ & $\STs$ & $1 \cdot 1 = 1$\\
        \STgroup{J\_8}     & $= 1$ & $= 1$ & $\geq 2$ & $= 1$ & $1 \cdot 2 = 2$\\
        \STgroup{J\_9}     & $= 1$ & $= 1$ & $= 1$ & $\STs$ & $2 \cdot 1 = 2$\\
        \STgroup{J\_10}    & $\geq 2$ & $= 1$ & $= 1$ & $= 1$ & $1 \cdot 2 = 2$\\
        \STgroup{J\_11}    & $= 1$ & $= 1$ & $= 1$ & $= 1$ & $1 \cdot 1 = 1$\\
        \hline
        \STgroup{K\_1}     & $= 1$ & $\STt$ & $\geq 2$ & $\STs$ & $2 \cdot 2 = 4$\\
        \STgroup{K\_2}     & $\geq 2$ & $\STt$ & $= 1$ & $\STs$ & $2 \cdot 2 = 4$\\
        \STgroup{K\_3}     & $\geq 2$ & $\STt$ & $\geq 2$ & $= 1$ & $2 \cdot 4 = 8$\\
        \STgroup{K\_4}     & $= 1$ & $\STt$ & & $\STt$ & $1 \cdot 3 = 3$\\
        \STgroup{K\_5}     & $= 2$ & $\STt$ & & $\STt$ & $1 \cdot 3 = 3$\\
        \STgroup{K\_6}     & $= 1$ & $\STt$ & $= 1$ & $\STs$ & $2 \cdot 1 = 2$\\
        \STgroup{K\_7}     & $= 1$ & $\STt$ & $\geq 2$ & $= 1$ & $2 \cdot 2 = 4$\\
        \STgroup{K\_8}     & $\geq 2$ & $\STt$ & $= 1$ & $= 1$ & $2 \cdot 2 = 4$\\
        \STgroup{K\_9}     & $= 1$ & $\STt$ & $= 1$ & $= 1$ & $2 \cdot 1 = 2$
    \end{tabular}
    \caption{Case prototype definitions for degree $4$ of $\STv$ in the trident case.
    For asymmetric prototypes, we multiply the number of covered configurations by $2$ to account for the reflected variants.
    Observe that a prototype is symmetric if and only if the entries in columns $\STpath_2$ and $\STpath_4$ are equal.}
    \label{tab:case_groups_deg_4_trident}
\end{table}

\subsection{Computer-generated solutions for case prototypes}
\label{subsec:hierarchical_solutions}

We generated solutions for the case prototypes in groups \STgroup{A}-\STgroup{K} using a computer-aided search.
This section explains how these solutions are structured.
The general idea is the following:
A case prototype represents a subgraph of $S$ that is identified by the arrangement of the first $1$--$3$ edges of the free paths incident to $\STv$.
The conditional transformations presented in Section~\ref{subsec:conditional_solutions} demonstrate how such a subgraph can be replaced by a different subgraph that reduces the number of $60^\circ$ angles in $S$ while maintaining the Steiner tree's size and connectivity.
However, for many case prototypes, a direct replacement with these properties does not exist.
To find a suitable transformation solving the prototype, more information on the neighborhood of the subgraph in $S$ is required.
We first formalize the subgraph replacement operation, using \emph{partial Steiner trees}.
Thereby, we generalize the operation to larger subgraphs and characterize the properties of a suitable replacement for a subgraph of $S$.
Afterward, we describe how more information on the neighborhood of a subgraph in $S$ can be obtained, and how it can be used to specify a solution for a case prototype, even if a direct replacement does not exist.

\subsubsection{Partial Steiner Trees}
\label{subsubsec:partial_steiner_trees}

We will use partial Steiner trees to represent both the subgraphs to be replaced and the subgraphs replacing them.

\begin{definition}[Partial Steiner tree]
    \label{def:partial_steiner_tree}
    A \emph{partial (Steiner) tree} is a 3-tuple $R = (V_R, E_R, O_R)$, where $(V_R, E_R)$ is a finite subtree of the triangular grid graph $G = (V, E)$ and $O_R \subset E$ is a set of \emph{optional edges} such that $E_R \cap O_R = \emptyset$ and for all $e = \{u, v\} \in O_R$, $e \cap V_R \neq \emptyset$.
    Furthermore, $V_R$ is the disjoint union of three sets $\STverts_R \cup \STterms_R \cup \STreqs_R$, where nodes in $\STterms_R$ are marked as terminals and nodes in $\STreqs_R$ are marked as \emph{required branch nodes}.
    Let $\STsize{R} := |E_R|$ denote the \emph{size} of a partial tree $R$ and let $\STangles{R}$ denote the number of $60^\circ$ angles between edges in $E_R$ at Steiner vertices.
    
    We define the \emph{potential angles} of $R$ as the set $\SToptangles{R}$ of $60^\circ$ angles between edges $e \in E_R$ and $o \in O_R$ such that $e \cap o = \{u\} \subseteq V_R \setminus \STterms_R$ and $o \cap V_R = \{u\}$.

    Additionally, we define the set of \emph{virtual terminals} of $R$ as the set of all terminals and nodes with incident optional edges in $R$: $\STvterms_R := \STterms_R \cup \{u \in V_R \mid \exists\, o \in O_R: u \in o\}$.
\end{definition}
The optional edges $O_R$ allow us to specify how a partial tree $R$ may fit into $S$.
Together with the terminals and required branch nodes, they will provide ways to obtain more specific information on $S$ that can be exploited to find a suitable replacement for $R$.

\begin{definition}[Matching Steiner trees]
    \label{def:matching_steiner_trees}
    Let $f$ denote a congruent transformation in the triangular grid, i.e., a combination of translation, rotation, and reflection that maps the grid to itself.
    A partial tree $R$ \emph{matches} a Steiner tree $S$ for a terminal set $\STterms$ if there exists a transformation $f$ such that $S$ contains $f(R)$ as a subgraph, where
    \begin{itemize}
        \item $\forall\, v \in V_R: v \in \STterms_R \iff f(v) \in \STterms$ (marked terminals of $R$ match with terminals of $S$),
        \item $\forall\, v \in \STreqs_R: \STdeg_S(f(v)) \geq 3$ (required branches of $R$ have sufficient degree in $S$), and
        \item $\forall\, e \in E_S: e \cap f(V_R) \neq \emptyset \implies e \in f(E_R) \cup f(O_R)$ (edges in $S$ incident to nodes in $R$ only exist where $R$ has an edge or an optional edge).
    \end{itemize}
    We call the set of all Steiner trees matched by a partial tree $R$ the \emph{matching set} of $R$, denoted by $\STmset(R)$.
\end{definition}
\begin{figure}
    \centering
    \includegraphics{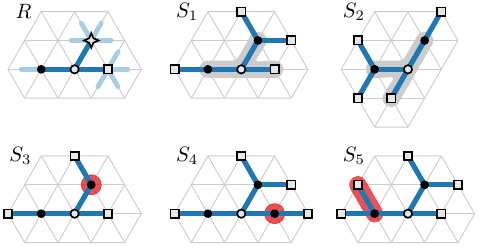}
    \caption{Partial Steiner tree $R$ (top left) with two Steiner trees that are matched by $R$ (top right) and three Steiner trees that are not matched by $R$ (bottom).
    The nodes that are matched to $\STv$ are marked by an empty circle.
    The star node in $R$ is a required branch node, and square nodes are terminals.
    Light blue lines indicate optional edges.
    For $S_2$, the transformation $f$ applies a reflection and a rotation.
    For the other trees, $f$ does not reflect or rotate $R$.
    In $S_3$--$S_5$, the red shaded elements indicate the reasons why matching $R$ with the tree does not work:
    In $S_3$, the highlighted node is not a branch node; in $S_4$, the highlighted node is not a terminal; and in $S_5$, the highlighted edge does not have a corresponding (optional) edge in $R$.
    Note that other transformations do not match $R$ to any of the bottom trees either.}
    \label{fig:partial_tree_example}
\end{figure}
See Fig.~\ref{fig:partial_tree_example} for an example.
In this example, $\SToptangles{R}$ contains one angle at the required branch node, between its down-left edge and optional left edge.
We may assume that every considered partial Steiner tree has at least one virtual terminal.
If a partial tree $R$ does not have a virtual terminal, the only graph matched by $R$ is $S = (V_R, E_R)$, a subtree of the triangular grid containing no terminals (and transformations of it).

We call an optional edge $o \in O_R$ with both endpoints in $V_R$ a \emph{bridge edge}.
If a partial tree $R$ contains a bridge edge $o$, then removing $o$ does not change the matching set of $R$:
Any Steiner tree $S \in \STmset(R)$ contains all nodes and edges of $R$, so the endpoints of $o$ are already connected in $S$.
If $S$ also contained $o$, it would have a cycle.
Therefore, we assume that the partial trees we consider are \emph{bridge-free}, i.e., do not contain any bridge edges.
Note that $\SToptangles{R}$ does not contain angles created with bridge edges.

Next, we define the properties a partial tree must satisfy to be a suitable replacement for $R$ in any Steiner tree matched by $R$.
\begin{definition}[Partial tree solution]
    \label{def:partial_tree_solution}
    Let $R$ and $R'$ be partial Steiner trees.
    $R'$ is called a \emph{solution} for $R$ if
    \begin{itemize}
        \item $\STterms_R = \STterms_{R'}$ ($R'$ does not change the set of terminals)
        \item $\STvterms_R \subseteq V_{R'}$ ($R'$ contains all virtual terminals of $R$),
        \item $O_R \subseteq E_{R'} \cup O_{R'}$ ($R'$ may turn optional edges into real edges but not remove them), and
        \item either $\STsize{R'} < \STsize{R}$ or $\STsize{R'} = \STsize{R}$ and \[\STangles{R'} + |\SToptangles{R'} \setminus \SToptangles{R}| < \STangles{R}.\]
    \end{itemize}
\end{definition}
The idea is that the solution $R'$ can be used as a template for solving any Steiner tree $S$ matched by $R$.
By ``solving'', we mean constructing a Steiner tree $S'$ for the same set of terminals that is smaller than $S$ or has the same size as $S$ but fewer $60^\circ$ angles.
We now prove that these conditions are sufficient to accomplish this.

\begin{figure}
    \centering
    \includegraphics{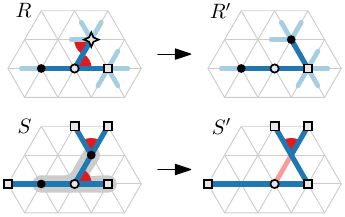}
    \caption{Example for a partial Steiner tree $R$, a solution tree $R'$, and their application to a Steiner tree $S$, resulting in a Steiner tree $S'$ with fewer $60^\circ$ angles at Steiner vertices.
    Here, we have $\STangles{R} = 1$ (red arc at $\STv$), and $\SToptangles{R}$ contains one angle at the required branch.
    For the solution tree, we have $\STangles{R'} = 0$ and $\SToptangles{R'} = \emptyset$.
    Note that $R'$ does not need to match the required branches of $R$.
    We obtain $\STangles{S} = 2 > 1 = \STangles{S'}$.}
    \label{fig:solution_example}
\end{figure}

\begin{lemma}
    \label{lem:partial_tree_solution}
    Let $R$ be a partial tree and $S \in \STmset(R)$ be a Steiner tree for terminal set $\STterms$ that is matched by $R$.
    Let $f$ be a transformation that matches $R$ with $S$ and let $R'$ be a solution for $R$.
    Construct a graph $S' = (S \setminus f(R)) \cup f(R')$ such that
    \begin{itemize}
        \item $V_{S'} = (V_S \setminus f(V_R)) \cup f(V_{R'})$,
        \item $E_{S'} = (E_S \setminus f(E_R)) \cup f(E_{R'})$, and
        \item if the resulting graph contains cycles, we remove arbitrary cycle edges from $f(E_{R'})$ until $S'$ is cycle-free.
    \end{itemize}
    Then, $S'$ is a Steiner tree for $\STterms$ and either $\STsize{S'} < \STsize{S}$ or $\STsize{S'} = \STsize{S}$ and $\STangles{S'} < \STangles{S}$.
\end{lemma}
\begin{proof}
    We assume wlog. that $f$ has been applied to both $R$ and $R'$, and omit its notation for simplicity.
    Observe that $R$, $S$, $R'$, and $S'$ all contain the virtual terminals of $R$.
    To see that $S'$ is well-defined, i.e., for every edge $e \in E_{S'}$, both endpoints of $e$ are contained in $V_{S'}$, consider any edge $e \in E_S \setminus E_R$ with an endpoint $x \in V_R$ (only these edges could potentially lose an endpoint).
    Since $R$ matches $S$ and contains $x$ but not $e$, $e$ must be optional in $R$.
    Thus, $x \in \STvterms_R \subseteq V_{R'} \subseteq V_{S'}$.
    
    Now, we show that $S'$ is connected, using the following claim.
    Informally, it says that all connection points between $R$ and the rest of $S$ are virtual terminals.

    \begin{claim}
        \label{claim:path_to_virtual_terminal}
        For every $u \in V_S \setminus V_R$, there exist a virtual terminal $q \in \STvterms_R$ and a (not necessarily free) path $\STpath$ from $u$ to $q$ in $S$ such that no edge of $\STpath$ lies in $E_R$.
    \end{claim}
    \begin{proof}[Proof of Claim~\ref{claim:path_to_virtual_terminal}]
        Let $u \in V_S \setminus V_R$ be arbitrary.
        Let $q \in \STvterms_R$ be a virtual terminal such that the unique path $\STpath$ between $u$ and $q$ in $S$ does not contain any other virtual terminal.
        Suppose for contradiction there is an edge $e \in E_R$ that belongs to $\STpath$.
        Let $e$ be chosen such that it is closest to $u$ on $\STpath$ and let $w \in e$ be its endpoint on the side toward $u$.
        We have $w \neq u$ because $u \notin V_R$.
        Thus, $\STpath$ contains another edge $e'$ with $w \in e'$, and $e' \notin E_R$ because $e$ was chosen as closest to $u$ on $\STpath$.
        Since $R$ matches $S$ and $e' \notin E_R$, it must hold that $e' \in O_R$, so $w \in \STvterms_R$.
        Because $w$ was chosen on the side of $e$ facing $u$, we have $w \neq q$, so $w$ is a virtual terminal on $\STpath$ closer to $u$, contradicting the choice of $q$.
        Therefore, the edge $e \in E_R$ cannot exist in $\STpath$.
    \end{proof}

    To show that $S'$ is connected, consider any node $u \in V_{S'}$.
    Since $R'$ is a connected subgraph of $S'$, it suffices to show that $u$ is connected to $R'$ (note that $R'$ may become disconnected by the removal of cycle edges, but $V_{R'}$ stays connected in $S'$ nevertheless).
    If $u \in V_{R'}$, we are done.
    If $u \notin V_{R'}$, $u$ cannot be in $V_R$ since $u$ still exists in $S'$.
    Then, Claim~\ref{claim:path_to_virtual_terminal} provides a path $\STpath$ in $S$ that connects $u$ to $R'$ and contains no edges in $E_R$.
    Thus, $\STpath$ still exists in $S'$ and connects $u$ to $R'$.

    Next, observe that $\STterms \subseteq V_{S'}$ since every terminal node contained in $V_R$ (and therefore removed from $S$) must be contained in $V_{R'}$ (and is therefore added to $S'$ again).
    The cycle removal step never removes or disconnects any nodes because after removing a cycle edge, both endpoints of the edge are still connected to the remaining graph, and an edge where one endpoint has degree $1$ cannot lie on a cycle.
    It is always sufficient to remove edges from $E_{R'}$ during the cycle removal because $S$ is a tree:
    Every cycle in $S'$ that does not contain an edge from $E_{R'}$ would have to exist in $S$ already.
    Therefore, the cycle removal step is applicable as described, and $S'$ is a Steiner tree for $\STterms$.

    Since $E_R \subseteq E_S$, we have
    \[
        \STsize{S'} = |(E_S \setminus E_R) \cup E_{R'}| \leq |E_S \setminus E_R| + |E_{R'}| = \STsize{S} - \STsize{R} + \STsize{R'},
    \]
    which implies $\STsize{S'} \leq \STsize{S}$ because $\STsize{R'} \leq \STsize{R}$.
    If $\STsize{R'} < \STsize{R}$, we get $\STsize{S'} < \STsize{S}$.

    It remains to be shown that if $\STsize{S'} = \STsize{S}$, we have $\STangles{S'} < \STangles{S}$.
    We will use the following claim to show this.
    Intuitively, if $R'$ contains any elements that intersect with $S$ during the replacement, the operation will result in a smaller tree.

    \begin{claim}
        \label{claim:overlaps_imply_shortening}
        If there exists a node $u \in (V_{R'} \cap V_S) \setminus V_R$, then $\STsize{S'} < \STsize{S}$.
    \end{claim}
    \begin{proof}[Proof of Claim~\ref{claim:overlaps_imply_shortening}]
        Let $u \in (V_{R'} \cap V_S) \setminus V_R$ be arbitrary.
        Then $u$ is not a virtual terminal, and by Claim~\ref{claim:path_to_virtual_terminal}, there exists a path $\STpath$ in $S$ from $u$ to a virtual terminal $q$ such that no edge of $\STpath$ is in $E_R$.
        Suppose there exists some edge $e \in E_{R'}$ that belongs to $\STpath$.
        Then we already get $\STsize{S'} < \STsize{S}$ since removing $R$ from $S$ removes exactly $\STsize{R}$ edges, where $\STsize{R} \geq \STsize{R'}$, while adding $R'$ adds at most $\STsize{R'} - 1$ edges.
        Now, suppose no edge of $\STpath$ is in $E_{R'}$.
        Since $R'$ is a tree, there must also be a unique path $\STpath'$ between $u$ and $q$ in $R'$.
        But then, $\STpath$ and $\STpath'$ form a cycle, allowing the removal of some edge in $\STpath'$, so $S'$ becomes smaller in this case as well.
    \end{proof}

    Now, suppose $\STsize{S'} = \STsize{S}$, then we have $\STsize{R'} = \STsize{R}$ and
    \begin{equation}
        \STangles{R'} + |\SToptangles{R'} \setminus \SToptangles{R}| < \STangles{R}.
        \label{eqn:solution_angle_count}
    \end{equation}
    We examine how the number of $60^\circ$ angles in $S$ changes when removing $R$ and adding $R'$.
    First, when removing $R$ from $S$, all angles counted by $\STangles{R}$ are removed (these angles have two edges in $E_R \cap E_S$).
    Additionally, some angles from $\SToptangles{R}$ may be removed (these angles have one edge in $E_R \cap E_S$ and one edge in $O_R \cap E_S$).
    The former contributes $- \STangles{R}$ to the change in the angle count.
    The latter is accounted for in the next step.

    Next, when adding $R'$ to the remaining graph, all angles counted by $\STangles{R'}$ may be added to $S'$.
    This contributes at most $\STangles{R'}$ to the angle count.
    Additional new angles may occur between edges in $E_{R'}$ and other edges in $E_S \setminus E_{R'}$.
    We ensure that all angles of this type are counted, while omitting ones that were already present in $S$.
    Consider any such angle between the edges $e \in E_{R'}$ and $o \in E_S \setminus E_{R'}$ at some node $u$.
    Since $o$ is present in $S'$, it was not removed in the first step, so $o \notin E_R$.
    By Claim~\ref{claim:overlaps_imply_shortening}, $u \notin V_R$ implies $\STsize{S'} < \STsize{S}$, contradicting our assumption that $\STsize{S'} = \STsize{S}$.
    Thus, $u \in V_R$, which means that $o \in O_R$ since $R$ matches $S$.
    Because $R'$ is a solution for $R$ and $o \notin E_{R'}$, we must have $o \in O_{R'}$.

    $o$ is not a bridge edge in $R$ or $R'$ since the other endpoint $w$ of $o$ cannot be in $V_R$ or $V_{R'}$:
    Since $u \in V_R$ and $o \in O_R \cap E_S$, $w \in V_R$ would imply that $o$ is a bridge edge in $R$ and $S$ has a cycle.
    If $w \in V_{R'}$, then $w \in (V_{R'} \cap V_S) \setminus V_R$, so $\STsize{S'} < \STsize{S}$ by Claim~\ref{claim:overlaps_imply_shortening}.

    Therefore, the considered angle between $e$ and $o$ is contained in $\SToptangles{R'}$.
    This already shows that counting $\SToptangles{R'}$ covers all new angles not counted by $\STangles{R'}$.

    Now, consider two cases.
    First, if $e \notin E_S$, we have to count the angle's contribution because it did not exist before the transformation.
    Then, we have $e \notin E_R$ since $R$ matches $S$, and the angle does not occur in $\SToptangles{R}$.
    Second, if $e \in E_S$, then the angle already existed in $S$, and we do not have to count it as new.
    If $e \notin E_R$, then $\STsize{S'} < \STsize{S}$ since adding $R'$ contributes at most $\STsize{R'} - 1$ edges.
    By our assumption that $\STsize{S'} = \STsize{S}$, we must have $e \in E_R$.
    This means that this angle is contained in $\SToptangles{R}$.
    Together, the two cases show that all angles that must be counted are not contained in $\SToptangles{R}$, while all potential angles that do not have to be counted are contained in $\SToptangles{R}$.

    Combining these counting arguments with Equation~\ref{eqn:solution_angle_count}, we obtain
    \[
        \STangles{S'} \leq \STangles{S} - \STangles{R} + \STangles{R'} + |\SToptangles{R'} \setminus \SToptangles{R}| < \STangles{S}.\qedhere
    \]
\end{proof}
See Fig.~\ref{fig:solution_example} for an example of the transformation.

\subsubsection{Solution hierarchies}
\label{subsubsec:solution_hierarchie}

To solve all case prototypes in the groups \STgroup{A}-\STgroup{K} presented in Section~\ref{subsec:conditional_solutions}, we transform the prototypes into partial Steiner trees and provide explicit solutions for all of them.
Recall that a case \emph{prototype} is a graph obtained by fixing the first edges of the free paths incident to the considered node $\STv$, and that some of the paths also have a fixed endpoint.
For the other paths, the specified edges only define a minimum required length, and the paths may end there or continue arbitrarily.
A case prototype represents all Steiner trees $S$ that contain the prototype's configuration of edges (or some rotation and reflection of it) for some choice of $\STv \in V_S$.
We reuse the notion of a matching set $\STmset(\STgroup{P\_j})$ to denote the set of all Steiner trees $S$ for which the incident free paths of some node $\STv \in V_S$ satisfy the constraints of \STgroup{P\_j}, up to symmetry.
We will define a set of partial Steiner trees for each prototype such that the matching sets of the partial trees contain all Steiner trees represented by the prototype.

\subparagraph*{Representing prototypes with partial Steiner trees.}

Recall that the endpoints of a free path are \emph{pivots}, i.e., terminals or branch nodes.
A case prototype does not specify the types of the fixed endpoints in its configuration.
However, a partial tree must decide whether a node is a terminal because the corresponding node in a matching Steiner tree must match its type.
Therefore, we provide \emph{multiple} partial trees for a case prototype, such that for every fixed endpoint, some trees specify the node as a terminal and some as a required branch.

\begin{figure}
    \centering
    \includegraphics{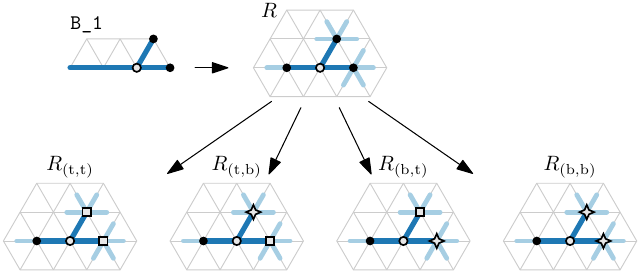}
    \caption{Constructing partial Steiner trees from prototypes, using \STgroup{B\_1} as an example.
    Its constraints are $\STplen{\STpath_1} = 1 \wedge \STplen{\STpath_2} = 1 \wedge \STstraight{\STpath_3}$, so we fix the types of $2$ endpoints, giving $2^2 = 4$ trees.}
    \label{fig:prototype_to_tree}
\end{figure}

The set of partial trees for a case prototype \STgroup{P\_j} is constructed as follows:
Let $\{v_1, \ldots, v_k\}$ be the fixed endpoints of the paths incident to $\STv$ in \STgroup{P\_j}, i.e., the endpoints of the paths $\STpath_i$ with a constraint of the form $\STplen{\STpath_i} = \ell$ in the prototype's definition.
Let $\STpath_i'$ denote the path consisting of the first (up to) $3$ edges of $\STpath_i$ in \STgroup{P\_j}.
If $\STpath_i$ has a constraint of the form $\STplen{\STpath_i} = \ell$ or $\STplen{\STpath_i} \geq \ell$, then $\STplen{\STpath_i'} = \ell$; note that every $\STpath_i$ has exactly one such constraint for some $\ell \geq 1$ and the corresponding edges are well-defined.
We construct a partial Steiner tree $R$ such that:
\begin{itemize}
    \item For every $\STpath_i$ with a constraint $\STplen{\STpath_i} = \ell$, $R$ contains $\STpath_i'$.
    \item For every $\STpath_i$ with a constraint $\STplen{\STpath_i} \geq \ell$, $R$ contains the first $\STplen{\STpath_i'} - 1$ edges of $\STpath_i'$.
    The last edge of $\STpath_i'$ is an optional edge of $R$.
    \item Every fixed endpoint $v_i \in \{v_1, \ldots, v_k\}$ has optional edges in all directions where the grid neighbor of $v_i$ is not already in $V_R$ (the condition ensures that $E_R \cap O_R = \emptyset$ and that $R$ remains bridge-free).
    \item $R$ does not contain any other nodes or (optional) edges, and all nodes are in $\STverts_R$ (no terminals or required branch nodes yet).
\end{itemize}
Finally, using $R$ as a template, we construct the set of partial Steiner trees for \STgroup{P\_j} by assigning types to all $v_1, \ldots, v_k$.
For each combination $c \in \{\text{terminal}, \text{branch}\}^k$, we assign type $c_i$ to $v_i$, producing a partial Steiner tree $R_c$.
We obtain a set of $2^k$ distinct partial Steiner trees for \STgroup{P\_j}.
See Fig.~\ref{fig:prototype_to_tree}.

By this construction, every Steiner tree that contains the configuration of \STgroup{P\_j} is matched by at least one of the partial trees:
If $S$ satisfies the constraints of \STgroup{P\_j} for some choice of $\STv \in V_S$, then the free paths incident to $\STv$ must start with the required edges $\STpath_i'$, and every path with a fixed length in \STgroup{P\_j} ends at a terminal or a branch in $S$.
The combination $c$ of these endpoints determines which partial Steiner tree $R_c$ matches $S$.
There cannot be any edges in $S$ connecting to $R_c$ in positions where $R_c$ does not have an optional edge because such an edge must either connect to $\STv$ (in which case $\STv$ would have an additional incident path), connect to an inner node of a free path (which would decrease the length of the path, violating its constraint), or close a cycle.
The second-last node of each path $\STpath_i'$ without a fixed endpoint only allows an edge in the direction specified by $\STpath_i'$.
Since $S$ satisfies \STgroup{P\_j}, it contains this edge; $S$ is matched by $R_c$ regardless of how the path continues in $S$.
Therefore, we have
\[
    \STmset(\STgroup{P\_j}) \subseteq \bigcup_{c \in \{\text{terminal}, \text{branch}\}^k} \STmset(R_c).
\]
If we specify solutions for all constructed partial trees $R_c$, we thereby prove Lemma~\ref{lem:better_trees} for all Steiner trees in $\STmset(\STgroup{P\_j})$.
Note that Definition~\ref{def:matching_steiner_trees} already accounts for congruent transformations, so two partial Steiner trees $R$ and $R'$ that are congruent to each other have the same matching set.
It therefore suffices to provide a solution for one of them.
For the same reason, prototypes \STgroup{G\_1'}, \STgroup{G\_3'}, and \STgroup{G\_5'} can be omitted.

\subparagraph*{Constructing solutions for partial Steiner trees}

Now, observe that not every partial Steiner tree has a solution.
The partial tree in Fig.~\ref{fig:partial_tree_example}, for example, has no solution because there is no arrangement of $3$ or fewer edges that connects the virtual terminals (all nodes except $\STv$) and reduces the number of (potential) angles.
To solve this problem, we present a hierarchical decomposition method that covers the matching set of a partial tree with the matching sets of several new partial trees, each providing more information than the original tree.

\begin{figure}
    \centering
    \includegraphics{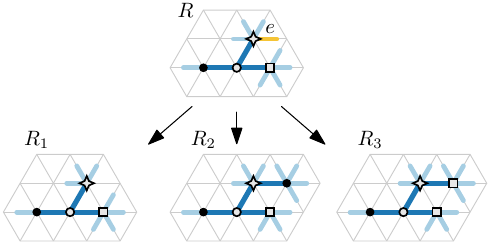}
    \caption{Example for a refinement step of a partial Steiner tree $R$ using its optional edge $e$.
    In $R_1$, $e$ has been removed.
    In $R_2$, $e$ has been added and leads to a non-terminal node.
    In $R_3$, $e$ has been added and leads to a terminal node.}
    \label{fig:hierarchy_step}
\end{figure}

Consider some bridge-free partial Steiner tree $R$.
If there is a solution $R'$ for $R$, we can solve all Steiner trees in the matching set $\STmset(R)$ by applying $R'$ according to Lemma~\ref{lem:partial_tree_solution}.
Otherwise, let $e = \{u, v\} \in O_R$ with $u \in V_R$ be some optional edge of $R$, and define the following three \emph{refined} partial Steiner trees:
\begin{itemize}
    \item $R_1 = \STrefine_1(R, e)$ is obtained from $R$ by removing $e$ from $O_R$.
    \item $R_2 = \STrefine_2(R, e)$ is obtained by moving $e$ from $O_R$ to $E_R$, adding the new non-terminal node $v$ to $\STverts_R$, adding optional edges to $v$ in all directions without proper edges, and finally, removing all bridge edges.
    \item $R_3 = \STrefine_3(R, e)$ is obtained from $R_2$ by turning $v$ into a terminal, i.e., moving $v$ from $\STverts_R$ to $\STterms_R$.
\end{itemize}
See Fig.~\ref{fig:hierarchy_step} for an example.

Consider any Steiner tree $S \in \STmset(R)$ and any optional edge $e$ of $R$.
Then, $S$ is contained in the matching set of at least one $\STrefine_i(R, e)$:
Given a transformation $f$ that maps $R$ to a subgraph of $S$, we simply check whether $f(e)$ exists in $E_S$.
If it does not exist, we have $S \in \STmset(\STrefine_1(R, e))$.
Otherwise, we have $S \in \STmset(\STrefine_i(R, e))$, where $i = 2$ if the node at the end of $f(e)$ in $S$ is not a terminal and $i = 3$ if it is a terminal.
Note that $f$ is not necessarily unique and $S$ may be contained in multiple of the matching sets.
Thus, if we find solutions $R_1'$, $R_2'$, and $R_3'$ for the refined trees $R_1$, $R_2$, and $R_3$, we have found solutions for all Steiner trees in the matching set of $R$.

This logic can be applied recursively to the refined versions of $R$ as well.
If we find no direct solution for $R_i$, we choose another optional edge $e_i \in O_{R_i}$ and examine the refined versions $\STrefine_j(R_i, e_i)$.
We represent the resulting hierarchy of partial trees for $R$ as a ternary tree where each node represents a partial Steiner tree, and the children of a node represent its refined versions.
The leaves of the tree are partial Steiner trees for which solutions are known or whose matching sets are empty.
This can happen when $\STrefine_1$ removes an optional edge from a required branch such that its maximum possible degree is less than $3$.
Finding such a tree (of finite size) for some partial tree $R$ proves that Lemma~\ref{lem:better_trees} holds for all Steiner trees $S \in M(R)$.
We provide computer-generated solution trees for all partial Steiner trees corresponding to the case groups \STgroup{A}-\STgroup{K} (omitting symmetric variants), thereby covering all Steiner trees that were not already covered by general solution patterns in the prior sections.
This concludes the proof of the existence claim in Lemma~\ref{lem:better_trees}.

To show that, given some Steiner tree $S$ with $\STangles{S} > 0$, a new tree $S'$ with $\STsize{S'} < \STsize{S}$ or $\STsize{S'} = \STsize{S}$ and $\STangles{S'} < \STangles{S}$ can be computed in polynomial time in $\STsize{S}$, consider the following algorithm:
First, find an arbitrary $\STv \in V_S$ with an incident $60^\circ$ angle.
We check the cases in the order in which they were presented.
If all incident edges of $\STv$ are consecutive, apply the shortening transformation from Section~\ref{subsec:consecutive_edges}.
Otherwise, compute the free paths $\STpath_1, \ldots, \STpath_k$ starting at $\STv$.
Determine the main and the turning direction of each path.
If path flip operations can be used to shorten the tree, apply the corresponding operation from Section~\ref{subsec:turning_paths_shorten}.
Otherwise, if $\STv$ has degree $3$ / degree $4$ (X) / degree $4$ (trident), check the conditions \ref{eqn:condition_d3_1}--\ref{eqn:condition_d3_3} / \ref{eqn:condition_d4X_1}--\ref{eqn:condition_d4X_2} / \ref{eqn:condition_d4trident_1}--\ref{eqn:condition_d4trident_2}, respectively.
If one of the conditions holds, apply the corresponding transformation from Sections~\ref{subsubsec:deg3_conditions}--\ref{subsubsec:deg4_trident_conditions}.
If no condition holds, there must be a case prototype matching the configuration of the free paths at $\STv$.
For all prototypes in groups \STgroup{A}--\STgroup{F} / \STgroup{G}--\STgroup{I} / \STgroup{J}--\STgroup{K}, check if the free paths satisfy the prototype's conditions.
The check will succeed for some prototype \STgroup{P\_j}.
Now, use the combination of terminals and branch nodes in $S$ at the endpoints of the free paths $\STpath_i$ that have a fixed length in \STgroup{P\_j} to determine which partial Steiner tree $R_c$ matches $S$.
Let $R := R_c$ be the root of the solution hierarchy generated for $R_c$.
While $R$ does not have a specified solution, repeat the following:
Let $R_1$, $R_2$, and $R_3$ be the children of $R$, generated using the optional edge $e \in O_R$.
If $e \notin E_S$, set $R := R_1$.
If $e \in E_S$ and the endpoint outside of $R$ is not a terminal, set $R := R_2$.
Otherwise, set $R := R_3$.
When a leaf $R$ is reached, apply its specified solution $R'$ according to Lemma~\ref{lem:partial_tree_solution}.

After computing the free paths at $\STv$, we can determine a rotation and/or reflection of $S$ such that the configuration of paths matches the orientation we presented.
The number of conditions to check for path flips, conditional transformations, and prototype conditions is constant.
Every generated solution hierarchy has constant height, and the partial trees at their leaves also have constant size.
The only operations that depend on $\STsize{S}$ are finding $\STv$, computing the $\STpath_i$ and their turning behavior, applying path flip operations, and removing cycle edges.
Assuming that $S$ and $\STterms$ are given in some standard graph representation for the triangular grid, the algorithm has a polynomial runtime in $\STsize{S}$.

\end{document}